\documentclass[lettersize,journal]{IEEEtran}
\usepackage{amsmath,amsfonts}
\usepackage{algorithmic}
\usepackage{algorithm}
\usepackage{array}
\usepackage[caption=false,font=normalsize,labelfont=sf,textfont=sf]{subfig}
\usepackage{textcomp}
\usepackage{stfloats}
\usepackage{url}
\usepackage{verbatim}
\usepackage{graphicx}
\usepackage{multirow}
\usepackage{tikz}
\usepackage{cite}
\usepackage{threeparttable}
\usepackage{booktabs}
\usepackage{xcolor}
\usepackage{colortbl}
\definecolor{TDMPanelBlue}{HTML}{E8F1FB}
\definecolor{TDMPanelPeach}{HTML}{FFF1E3}
\definecolor{TDMPanelGreen}{HTML}{E8F4EA}
\definecolor{TDMPanelPurple}{HTML}{EFEAF7}
\definecolor{TDMBestCell}{HTML}{D6EFDF}

\usepackage{longtable}
\newif\ifTDMextendedappendix
\TDMextendedappendixfalse

\begin{document}

%\title{Task-Aware Extreme Workload Generation for Power Demand and Flexibility Assessment in GPU Data Centers}
\title{Synthesizing Extreme Computing Workload Scenarios for Grid-Interactive Data Center Studies}

\author{
 Sen~Shen,~%~\IEEEmembership{Student Member,~IEEE},
 Dongkun~Han,~%\IEEEmembership{Senior Member,~IEEE},
 Chen~Shen,~\IEEEmembership{Senior Member,~IEEE},
 Yue~Chen,~\IEEEmembership{Senior Member,~IEEE}
% \thanks{This work was supported by xxx (Corresponding author: Yue Chen)}
 \thanks{S. Shen, D. Han, and Y. Chen are with the Department of Mechanical and Automation Engineering, The Chinese University of Hong Kong. (email: \mbox{senshen@link.cuhk.edu.hk}, \{dkhan,~yuechen\}@mae.cuhk.edu.hk)}%
 \thanks{C. Shen is with the Department of Electrical Engineering, Tsinghua University, Beijing 100084, China. (email: shenchen@mail.tsinghua.edu.cn)}
}

% \markboth{Journal of \LaTeX\ Class Files}%


\maketitle

\begin{abstract}
The rapid growth of artificial intelligence is making data centers increasingly significant electricity consumers, and their impact on power grid operation has attracted growing attention. Studies of this impact rely on computing workload data, which are scarce, especially for extreme conditions such as a high task count, a high mean graphics processing unit (GPU) time per task, or both. This paper proposes a Task-aware Diffusion Model (TDM) to produce computing workload scenarios with complete task records (arrival times, batch membership, task types, GPU allocations, execution durations, and power) under arrival, resource, and mixed extreme conditions. On AcmeTrace, TDM reduces the distributional discrepancy of ordinary 24-hour workloads by 31.3\% relative to conditional statistics and covers more extreme subtypes under the same generation budget. Furthermore, we use the sizing problem of a substation serving the data center as an example to demonstrate the value of the generated extreme workload scenarios for power grid analysis. Under a wait-guard admission policy, adding TDM-generated extremes to real history yields a capacity that satisfies both task waiting time and grid import limits on held-out real data, whereas planning with real history alone or with baseline-generated extremes does not. Task-level replay further shows that the required capacity depends on the admission policy, which aggregate power profiles alone cannot reveal.
%Growing artificial intelligence workloads increase electricity demand in graphics processing unit data centers, motivating capacity and flexibility assessment under extreme conditions. Limited traces restrict extreme-scenario coverage, while aggregate power omits task-level execution information. We propose a Task-aware Diffusion Model (TDM) combining hierarchical arrivals and conditional task attributes to generate complete task sets under arrival, resource, and mixed extremes, with controls over intensity, temporal concentration, and arrival--resource alignment. On AcmeTrace, TDM reduces distributional discrepancy for ordinary 24-hour workloads by 46.3\% and 22.8\% relative to conditional statistics and block bootstrap, respectively, and broadens extreme-subtype coverage under the same budget. In shared-substation planning, adding TDM-generated extremes to real history increases the selected capacity from 4.60 to 4.70~MW under wait-guard admission, reducing the excess-import share on 13 held-out real extreme windows from 0.3046\% to 0.0444\%. Comparisons of constructed workload pairs further show that identical baseline power profiles can yield different amounts of deferred energy when task granularity changes. TDM supports joint assessment of grid capacity, excess imports, and additional task waiting under extreme computing demand.
\end{abstract}


\section{Introduction}
\label{sec:introduction}

\IEEEPARstart{T}{he} rapid growth of artificial intelligence (AI) has driven the continued expansion of data centers, which makes large graphics processing unit (GPU) clusters increasingly significant electricity loads and poses substantial operational challenges for power systems~\cite{colangelo2026ai}. On the one hand, the rising electricity consumption and peak demand of data centers strain existing power system infrastructure, which may lack sufficient ramping capability to maintain real-time power balance \cite{cao2022data}. On the other hand, the carbon footprint of this elevated electricity demand hinders the low-carbon transition of modern power systems \cite{radovanovic2023carbon}. Therefore, research into the energy management and impact analysis of grid-interactive data centers has attracted increasing attention \cite{wang2025comprehensive}.

Various works have looked into this topic. For example, the energy-aware joint scheduling of jobs and data in data centers was addressed via reinforcement learning and Boolean optimization \cite{ding2026energy}. Reference \cite{cao2026enhancing} further extended it to the co-optimization of energy management, workload scheduling, and cooling system operation. To address the uncertainty underlying data center operations, reference \cite{yang2023two} proposed a robust optimization framework for the joint workload and energy management within data centers. %Reference \cite{yang2023two} developed a two-stage robust optimization method that coordinates workloads and power supply under jointly uncertain task arrivals and photovoltaic output. 
An online optimization method was proposed in \cite{xie2024online} for the joint management of workload, energy, and temperature in data centers. More recently, a mixture-of-experts-based multi-critic deep reinforcement learning approach was developed to coordinate workload efficiency, energy consumption, and carbon emissions in data center microgrids \cite{liu2026mixture}. To analyze the impact of data centers on power grids, reference \cite{zhang2022remunerating} studied how electricity markets can remunerate the spatial and temporal load-shifting flexibility of data centers. The potential for data centers to contribute to grid stability and affordability was analyzed in \cite{colangelo2026ai}. The studies above rely on computing workload scenarios of data centers to validate the algorithms and conduct analyses.

However, publicly available computing workload data remains scarce, and existing datasets vary significantly in coverage and recorded metrics. For example, while the Alibaba PAI \cite{weng2022mlaas} and Helios \cite{hu2021characterization} datasets cover two and six months, respectively, neither provides measured power traces for energy-related analysis. Similarly, the Alibaba ASI \cite{li2026heterogeneity} trace covers six months across a heterogeneous GPU fleet with hourly resource logs, yet it also lacks corresponding power data. Although AcmeTrace \cite{hu2024characterization} incorporates power measurements alongside approximately six months of task records, such datasets remain rare overall, which greatly constrains research into grid-interactive data centers. More critically, extreme computing workload scenarios, such as surging task arrivals and high per-task resource demands, are exceptionally rare, limiting the operational analysis of data centers under severe stress. Therefore, synthesizing realistic extreme computing workload scenarios is urgently needed.

Scenario generation has been widely studied for renewable generation and conventional electrical loads. Reference~\cite{carmona2024joint} developed a joint stochastic model to capture forecast deviations and dependencies among load, solar, and wind power. Generative adversarial networks were used in~\cite{chen2018model} to generate wind and photovoltaic power scenarios that capture temporal patterns and spatial correlations across renewable sites. Conditional latent diffusion was used in~\cite{dong2024conditional} to generate forecast errors, which were then combined with deterministic forecasts to construct wind power scenarios. MultiLoad-GAN jointly synthesizes correlated customer loads \cite{hu2023multiload}, while ExDiffusion combines guided diffusion and extreme value theory to generate ordinary and extreme load trajectories \cite{yang2025exdiffusion}.
%MultiLoad-GAN jointly generates load profiles for customers served by the same distribution transformer while capturing their spatial and temporal correlations~\cite{hu2023multiload}. To represent extreme load conditions, ExDiffusion integrates guided diffusion with extreme value theory and generates both ordinary and extreme load trajectories \cite{yang2025exdiffusion}. These approaches support power system planning and operational analysis by providing power scenarios. 
% {\color{red}(Add 2 more references to this paragraph)}

%However, existing methods cannot be readily applied to the generation of extreme computing workload scenarios. First, unlike extreme renewable generation and load scenarios \cite{peng2024extreme}, extreme computing workloads lack a common definition. Extremeness may arise from a high task count, high mean GPU time per task, or both. Second, existing methods generate power trajectories only, which are insufficient for data center studies. A power trajectory is the outcome of a particular scheduling policy, and the same task set can produce different power profiles under different policies \cite{chen2020internet}. Data center studies require task-level information such as arrival times, resource requirements, and execution durations \cite{agarwal2024blox}.

However, existing methods cannot be readily applied to extreme computing workloads. First, unlike extreme renewable generation and load scenarios \cite{peng2024extreme}, extreme computing workloads lack a common definition, as extremeness may arise from a high task count, a high mean GPU time per task, or both. Second, existing methods generate power trajectories only, whereas data center studies require task-level information such as arrival times, resource requirements, and execution durations. This is because a power trajectory is the outcome of a particular scheduling policy, and even the same task set can produce different power profiles \cite{chen2020internet}.
%Second, power trajectories alone are insufficient. Data center studies require task arrival times, resource requirements, and execution durations, etc. \cite{agarwal2024blox}, because the same task set can produce different power profiles under different scheduling policies \cite{chen2020internet}.
%First, while extreme renewable generation and load scenarios are generally well defined \cite{peng2024extreme}, there is no consensus on what constitutes an extreme workload scenario. For example, an extreme workload scenario may involve an unusually high task count within a time window, an unusually high mean GPU time per task, or both. 
%Second, existing methods generate power trajectories only, while data center studies also require detailed task specifications, such as arrival times, resource requirements, and execution durations \cite{agarwal2024blox}. A historical power trajectory reflects only the outcome of a particular scheduling policy. Under a different policy, the same set of computing tasks may yield a different power profile \cite{chen2020internet}. Third, task records and power usage are intricately coupled, yet this coupling is rarely specified in public data center datasets. It is therefore necessary to first characterize the inherent relationship between task and power data, and then to synthesize extreme workload scenarios that are consistent with real-world operating conditions.

To fill the research gaps above, we propose a Task-aware Diffusion Model (TDM) to generate complete workload scenarios, consisting of task arrival times, batch membership, task types, GPU allocations, full execution durations, and estimated average GPU power per task,  from historical observations and specified extreme scenario types. Our main contributions are three-fold:

(1) We develop a TDM for computing workload scenario generation with three modules: extreme-scenario control, hierarchical arrival generation, and conditional task-attribute generation. The control module specifies workload intensity and temporal targets. The arrival module models the number and timing of submission events and their batch sizes. The task-attribute module models dependencies among task type, GPU allocation, and execution duration, and completes each task record with a conditional power model. Compared to existing work on data synthesis for renewable power and load, the proposed method can generate task arrivals, resource requirements, and associated power demands simultaneously while preserving batch structure and dependencies among task attributes, all of which are essential for data center studies.

(2) We define extreme computing workload scenarios and control scenario generation by regulating workload intensity, arrival concentration, and the temporal alignment of arrival and resource demand. This is achieved through event-count calibration, hourly profile shaping, and conditional task-attribute sampling. In the 24-h supported-arrival evaluation, the attainment rate improves by 7.2 and 27.8 percentage points over traditional conditional statistics and continuous block bootstrap methods, respectively.
% {\color{red}talk about how this is achieved. Also talk about the key metrics in the case study, and its advantages compared to two simple extreme workload generation method} 

(3) We design metrics to evaluate the quality of generated extreme computing workloads. Distributional discrepancy and conditional duration scores assess realism, while request attainment and subtype coverage measure control reliability and diversity. In addition, shared-substation capacity studies demonstrate how generated extremes reveal additional capacity requirements. Task-level replay compares excess imports and additional start delays under different admission policies and shows that workloads with identical baseline power profiles can defer different amounts of energy.
% {\color{red}Talk about why those metrics are chosen. What kinds of problems are used to evaluate the usefulness of the generated data in power systems}

The remainder of this paper is organized as follows. Section~\ref{sec:problem_formulation} defines the extreme computing workload scenarios. Section~\ref{sec:tdm} presents the proposed TDM, whose performance is validated in Section~\ref{sec:experiments}. Section~\ref{sec:conclusion} concludes this study.

\section{Extreme Computing Workload Scenarios}
\label{sec:problem_formulation}

% {\color{red}(add 1-2 sentence to summarize what are introduced in this section)}
%This section introduces the workload scenario generation problem and defines the arrival, resource, and mixed extreme conditions and the workload generation objective.

This section defines the extreme computing workload scenarios and introduces the extreme-scenario control module.
%that sets workload intensity and hourly distribution targets to be used in the generation modules in the next section.

% \subsection{Historical Background and Task Representation}
\subsection{Task Representation and Extreme Scenarios}
\label{sec:workload_representation}

Consider a GPU data center receiving a continuous stream of computing tasks. We study the generation of future workloads from an observed operating context. Let $t_0$ denote a generation origin selected from a real workload trace, $\mathcal{H}_0$ denote the preceding workload history, and $\mathcal{S}_0$ denote the state of tasks running or queued at that origin. Together, they form the initial background $\mathcal{B}_0=(\mathcal{H}_0,\mathcal{S}_0)$. The history provides context for generation, while the existing task state initializes subsequent operational evaluation.

Given $\mathcal{B}_0$, we generate tasks in consecutive one-hour steps over an evaluation horizon $T$:
\begin{equation}
\mathcal{W}_T=\{x_i\}_{i=1}^{N_T},
\qquad
x_i=(a_i,e_i,\ell_i,G_i,D_i,P_i).
\label{eq:workload_representation}
\end{equation}
Here, $N_T$ is the generated task count, $a_i$ is the arrival time relative to $t_0$, $e_i$ identifies the submission event and $\ell_i$, $G_i$, $D_i$, and $P_i$ denote the task type, GPU count, execution duration, and average total power drawn by the allocated GPUs during execution. Tasks within the same submission event share an arrival time, preserving the structure of batch submissions.

Let $\Omega_T$ be the space of valid task sets, with $a_i\in[0,T)$, types and GPU counts in predefined sets, and non-negative durations and power. Full durations are retained even when execution extends beyond the window. The initial state $\mathcal{S}_0$ is separate from $\mathcal{W}_T$. Consequently, generated task counts and attribute statistics refer to new arrivals within the window.

%Let $\Omega_T$ denote the space of task sets with valid attributes. Each task has $a_i\in[0,T)$, a type and GPU count drawn from their predefined sets, and nonnegative duration and power. The full execution duration is retained, allowing a task to continue beyond the window boundary. The initial task state $\mathcal{S}_0$ is recorded separately from the generated arrivals $\mathcal{W}_T$. Consequently, generated task counts and attribute statistics refer to new arrivals within the window.

%\subsection{Extreme Conditions and Generation Objective}
%\label{sec:extreme_conditions}

We consider three types of extreme workload scenarios: arrival (A), resource (R), and mixed (M) extremes, corresponding to elevated arrival volume, elevated resource demand per task, and their joint occurrence. For a non-empty workload, normalized arrival and resource intensities are defined as
\begin{equation}
s_A(\mathcal{W}_T)=\frac{N_T}{\tau_A},
\qquad
s_R(\mathcal{W}_T)=
\frac{\sum_{i=1}^{N_T}G_iD_i}{N_T\tau_R}.
\label{eq:extreme_intensities}
\end{equation}
For an empty workload, we set $s_A=s_R=0$. %Empty workloads are valid outputs under O generation but do not satisfy any A, R, or M request. 
The thresholds $\tau_A$ and $\tau_R$ specify extreme arrival volume and mean task GPU time, respectively. They are set to the empirical 95th percentiles of the corresponding statistics computed from training windows only and remain fixed during generation and evaluation. Using mean GPU time per task distinguishes increases in individual resource demand from increases in task count. The target regions for the three request types are
\begin{subequations}
\label{eq:extreme_regions}
\begin{align}
\Omega_A
&=\{\mathcal{W}_T\in\Omega_T:
s_A(\mathcal{W}_T)\geq1\},
\label{eq:extreme_regions_a}\\
\Omega_R
&=\{\mathcal{W}_T\in\Omega_T:
s_R(\mathcal{W}_T)\geq1\},
\label{eq:extreme_regions_r}\\
\Omega_M
&=\Omega_A\cap\Omega_R.
\label{eq:extreme_regions_m}
\end{align}
\end{subequations}
%Thus, A and R specify their respective intensity requirements, while M requires both. These regions overlap: a workload satisfying the mixed condition also satisfies the individual arrival and resource conditions.

Given a real initial background $\mathcal{B}_0$, a window length $T$, and a scenario request $c\in\{\mathrm{O, A,R,M}\}$, the objective is to generate diverse workloads in $\Omega_T$ that attain the target region $\Omega_c$. Here, ordinary (O) generation refers to workloads with $s_A<1$ and $s_R<1$. 
%Region membership determines request attainment, while dependencies among task attributes and temporal associations characterize the structural fidelity of the generated workload.

%Workloads within the same target region can exhibit different intensities and temporal patterns. Similar arrival volumes may be concentrated within a short interval or distributed across the window, and similar resource intensities may arise from different task compositions. Mixed scenarios additionally differ in the alignment of arrival and resource-demand peaks. Scenario diversity therefore encompasses the distribution of intensities, task compositions, and temporal arrangements within the target region.

\subsection{Extreme-Scenario Control}
\label{subsec:tdm_control}

% {\color{red}(It is a bit strange that we suddenly talk about the arrival model in Section III-C)}

\begin{figure*}[!htbp]
    \centering
    \begin{minipage}{\textwidth}
        \centering
        \input{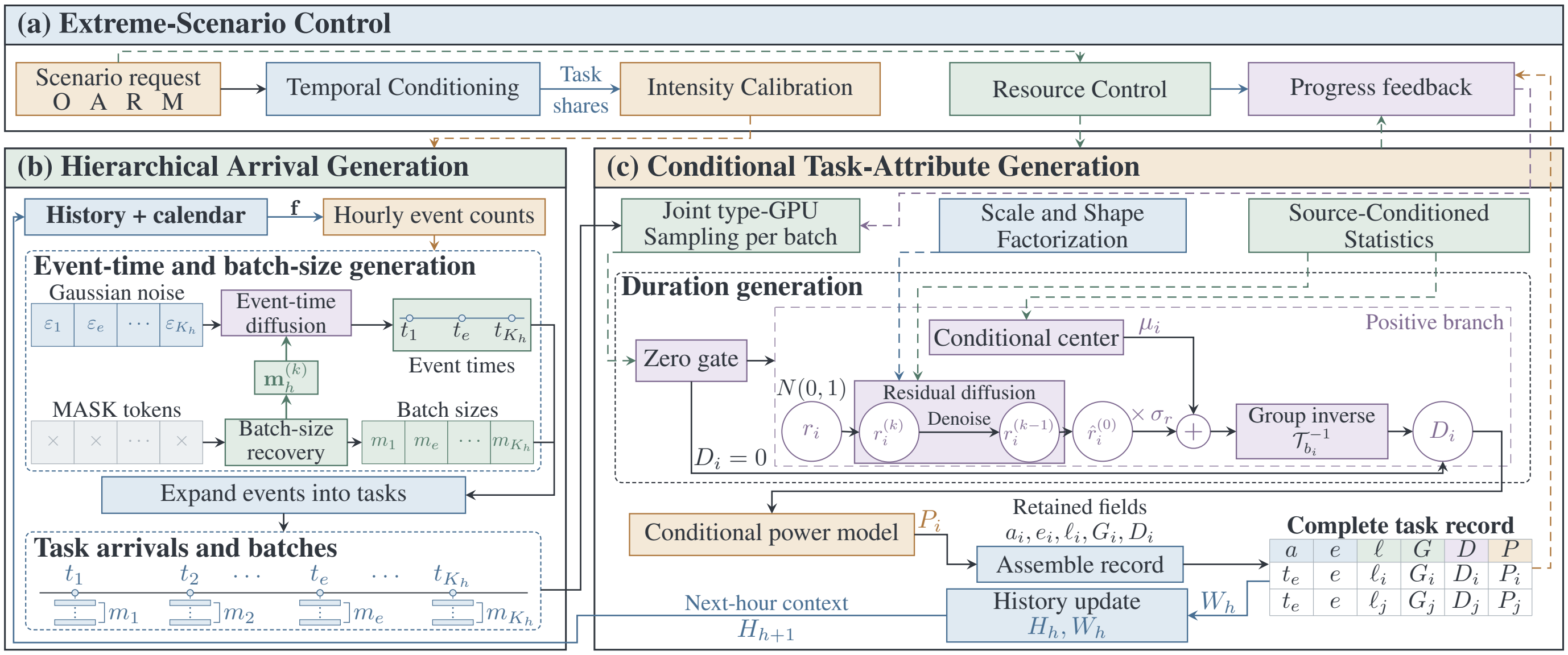}
    \end{minipage}
    \caption{Overall framework of TDM, combining extreme-scenario control, hierarchical arrival generation, and conditional task-attribute generation.}
    \label{fig:framework}
\end{figure*}

We develop an extreme-scenario control module that sets workload intensity and hourly distribution targets for the subsequent two generation modules. The overall framework of TDM consisting of these three modules is shown in Fig.~\ref{fig:framework}. Suppose the window horizon comprises $H$ one-hour intervals, with $T=H\times1\,\mathrm{h}$ and $h=0,\ldots,H-1$. Event $e$ contains $m_e$ tasks arriving
at $t_e$ relative to $t_0$. Thus, arrivals are $\{(t_e,m_e)\}_{e=1}^{K}$, where
$K=\sum_hK_h$ and $K_h$ is the hourly event count. Expanding event $e$ assigns $a_i=t_e$ and $e_i=e$ to its tasks, giving $N_T=\sum_e m_e$. 
%Ordinary generation (O) imposes no extreme-intensity requirement; Arrival (A) and resource (R) requests target task volume and mean GPU time per task, respectively; and mixed (M) requests target both and specify their temporal alignment.

% and the arrival fields in \eqref{eq:workload_representation}.

%O denotes ordinary generation without an extreme intensity requirement. A and R control arrival volume and mean resource demand per task, respectively, while M jointly controls both and their temporal alignment. %Arrival control accounts for batch sizes when determining hourly submission-event counts. 
%In the following, we introduce the controls for A, R, and M, respectively.

% \begin{figure*}
%     \centering
%     \includegraphics[width=0.95\textwidth]{TDM.pdf}
%     \caption{Overall framework of TDM, combining extreme-scenario control, hierarchical arrival generation, and conditional task-attribute generation.}
%     \label{fig:framework}
% \end{figure*}

\begin{figure}[!htbp]
    \centering
    \begin{minipage}{0.95\linewidth}
        \centering
        % Use \input{TC_IC} inside a single-column figure. Requires tikz and graphicx.
\begingroup%
\definecolor{tcInk}{HTML}{30363E}%
\definecolor{tcBlue}{HTML}{486F93}%
\definecolor{tcOrange}{HTML}{AE773D}%
\definecolor{tcBlueFill}{HTML}{E0EAF2}%
\definecolor{tcOrangeFill}{HTML}{F4E9D8}%
\definecolor{tcGrid}{HTML}{A1ADB7}%
\definecolor{tcGrayFill}{HTML}{EDF0F2}%
% The bar heights preserve the profiles illustrated in the original schematic.
\def\tcBars#1#2#3#4#5#6#7{%
  \foreach \bh [count=\col from 0] in {#7}{%
    \draw[draw=#5,fill=#6,line width=.37pt]
      ({#1+\col*#3},#2) rectangle ++(#4,{-\bh});}}%
\resizebox{\linewidth}{!}{%
\begin{tikzpicture}[
  x=1pt,y=-1pt,>=stealth,
  every node/.style={inner sep=0pt,outer sep=0pt,text=tcInk,
    font=\normalfont\fontsize{7.4}{8}\selectfont},
  tc/head/.style={font=\normalfont\bfseries\fontsize{8.15}{8.65}\selectfont},
  tc/frame/.style={draw=tcInk,rounded corners=2.6pt,line width=.48pt,
    dash pattern=on 2.65pt off 1.25pt},
  tc/wire/.style={->,draw=tcInk,line width=.55pt},
  tc/axis/.style={draw=tcGrid,line width=.32pt}]
% Panel outlines and titles
\draw[tc/frame] (6,0) rectangle (126.1,60);
\draw[tc/frame] (129.3,0) rectangle (246.4,60);
\node[tc/head] at (66.0,6.2) {Temporal Conditioning (TC)};
\node[tc/head] at (187.85,6.2) {Intensity Calibration (IC)};
%
% Temporal conditioning: base profile -> shape -> hourly task shares
\draw[tc/wire] (.1,33) -- (11.1,33);
\node at (2.4,27.8) {$\mathbf{w}$};
\tcBars{15.2}{45.1}{5.25}{3.35}{tcGrid}{tcGrayFill}{11.75,7.20,8.78,12.54}
\draw[tc/axis] (13.25,45.1) -- (36.8,45.1);
\node at (26.2,51.8) {Base profile};
\draw[tc/wire] (37.4,38.1) -- (45.9,38.1);
\draw[draw=tcBlue,fill=tcBlueFill,line width=.42pt] (46.5,27.1) rectangle (72.1,45.6);
\draw[draw=tcBlue,line width=.65pt]
  (49.1,43.0) .. controls (52.2,43.0) and (54.4,42.2) .. (56.7,35.3)
  .. controls (58.2,30.8) and (58.9,29.9) .. (59.4,29.9)
  .. controls (60.6,29.9) and (61.3,32.6) .. (62.3,35.4)
  .. controls (64.6,42.2) and (66.0,43.0) .. (69.7,43.0);
\node at (59.3,16.7) {$\beta,\kappa,\varphi$};
\draw[tc/wire,draw=tcBlue,densely dashed] (59.3,20.6) -- (59.3,26.8);
\node at (59.3,51.8) {Shape};
\draw[tc/wire] (73.1,38.1) -- (82.2,38.1);
\tcBars{84.2}{45.1}{8.08}{5.4}{tcBlue}{tcBlueFill}{6.93,15.25,11.09,6.55}
\draw[tc/axis] (82.7,45.1) -- (117.3,45.1);
\node at (120.2,46.25) {$h$};
\node at (103.8,21.1) {$\pi_{h}^{A}$};
\node at (101.4,51.8) {Task shares};
%
% Intensity calibration: divide by the conditional mean batch size, then normalize.
\node[anchor=west] at (132.1,15.15) {Mean batch sizes $\bar{m}_{h}$};
\def\tcCellSide{18}%
\foreach \entry [count=\col from 0] in
  {{\bar{m}_{0}},{\cdots},{\bar{m}_{h}},{\cdots},{\bar{m}_{H-1}}}{
  \draw[draw=tcOrange,fill=tcOrangeFill,line width=.32pt]
    ({132+\col*\tcCellSide},19.5) rectangle ++(\tcCellSide,\tcCellSide);
  \node[text=tcOrange,anchor=base] at ({132+(\col+.5)*\tcCellSide},30.25)
    {\scalebox{.63}{\normalfont\fontsize{10}{12}\selectfont$\entry$}};}
\node[circle,draw=tcOrange,fill=tcOrangeFill,line width=.42pt,minimum size=8.6pt]
  (ratio) at (145.4,49.5) {$\div$};
\draw[tc/wire,draw=tcOrange] ({132+2.5*\tcCellSide},{19.5+\tcCellSide})
  -- ({132+2.5*\tcCellSide},40.1) -- (145.4,40.1) -- (ratio.north);
\draw[tc/wire] (122.6,39.8) -- (134.3,39.8) -- (134.3,49.5) -- (ratio.west);
\node at (135.8,55.05)
  {\scalebox{.66}{\normalfont\fontsize{10}{12}\selectfont$\pi_{h}^{A}$}};
\node[draw=tcOrange,fill=tcOrangeFill,line width=.42pt,
  minimum width=36pt,minimum height=10.5pt] (normalize) at (175.9,49.5) {Normalize};
\draw[tc/wire] (ratio.east) -- (normalize.west);
\draw[tc/wire] (normalize.east) -- (200.55,49.5);
\tcBars{201.0}{53.4}{6.42}{4.75}{tcOrange}{tcOrangeFill}{5.61,10.27,13.17,9.77,12.35,7.37}
\draw[tc/axis] (200.1,53.4) -- (239.8,53.4);
\node at (229.8,32.3) {$q_{h}$};
\node at (241.25,55.65) {$h$};
\draw[tc/wire] (241.05,34.3) -- (252.1,34.3);
\node at (249.8,41.0) {$\mathbf{q}$};
\end{tikzpicture}%
}%
\endgroup
    \end{minipage}
    \caption{Temporal conditioning and intensity calibration for converting base hourly weights into hourly event probabilities.}
    \label{fig:tdm_tc_ic}
\end{figure}
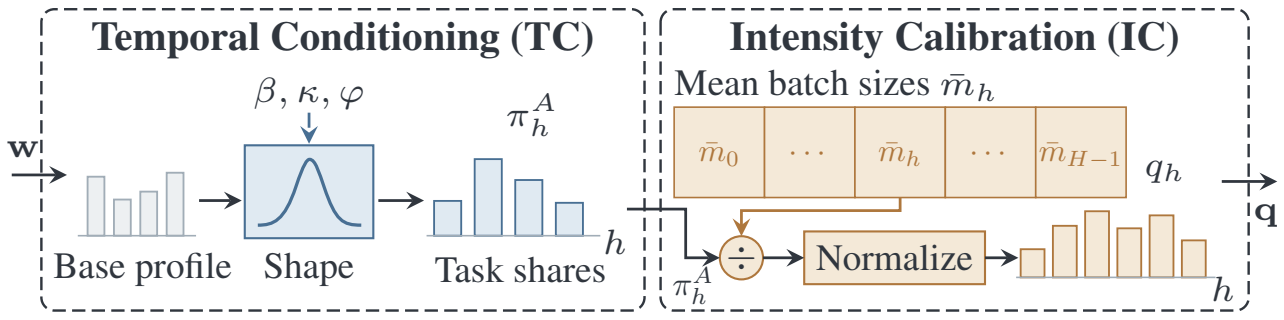

% {\color{red}The arrival model in Section~\ref{subsec:tdm_arrival} supplies normalized base hourly weights $\mathbf{w}=(w_0,\ldots,w_{H-1})$ and conditional mean batch sizes $\bar{m}_h$.} 
\subsubsection{Arrival Control}
Let $\mathbf{w}=(w_0,\ldots,w_{H-1})$ be normalized
base hourly arrival weights and $\bar m_h$ the conditional
mean batch size.
%Scenario control uses the normalized base hourly arrival weights $\mathbf{w}=(w_0\ldots,w_{H-1})$ and conditional mean batch size $\bar m_h$ associated with the selected activity mode. 
As illustrated in Fig.~\ref{fig:tdm_tc_ic}, Temporal Conditioning (TC) determines the target hourly task shares through
\begin{equation}
\pi_h^A=
\frac{(\widetilde{w}_h)^{\beta}\exp\!\left\{\kappa\cos(2\pi h/H-\varphi)\right\}}
{\displaystyle\sum_{j=0}^{H-1}(\widetilde{w}_j)^{\beta}\exp\!\left\{\kappa\cos(2\pi j/H-\varphi)\right\}}.
\label{eq:tdm_temporal_conditioning}
\end{equation}
Here, $\widetilde{w}_h>0$ is the smoothed, normalized counterpart of $w_h$, and the base weights $\mathbf{w}$ depend on historical conditions and the scenario request. The parameters $\beta$, $\kappa$, and $\varphi$ control the contribution of the base profile, temporal concentration, and phase, respectively.
%The request type influences $\mathbf{w}$ {\color{red}through activity-mode selection based on historical and calendar conditions}. 
%The resulting task shares $\pi_h^A$ depend on these base weights and the temporal parameters $\beta$, $\kappa$, and $\varphi$, rather than on the request type alone.

Intensity Calibration (IC) converts the task shares $\pi_h^A$ into hourly event probabilities:
\begin{equation}
q_h=
\frac{\pi_h^A/\bar{m}_h}
{\sum \nolimits_{j=0}^{H-1}\pi_j^A/\bar{m}_j}.
\label{eq:tdm_event_allocation}
\end{equation}
Larger batches require fewer events for the same task volume. For target normalized arrival intensity $u_A\geq1$, the desired task volume is $u_A\tau_A$. IC sets the pre-rounding mean of the positive-count branch to
\begin{equation}
\bar{K}=
{u_A\tau_A}/
{(\sum \nolimits_{h=0}^{H-1}q_h\bar{m}_h)}.
\label{eq:tdm_intensity_calibration}
\end{equation}
The quantities $\bar{K}$ and $\mathbf{q}=(q_0,\ldots,q_{H-1})$ control the event-count scale and hourly allocation. %Event-time diffusion subsequently generates positions within each hour.

\subsubsection{Resource Control}
Resource control guides the task composition and duration generation in Fig.~\ref{fig:framework}(c). Progress feedback includes the task count and accumulated GPU-time demand generated within the current request, elapsed request time, current hourly task count, and current batch size.
%Progress feedback uses the task count and accumulated GPU-time demand generated so far within the current request, together with elapsed time since request start, the current hourly task count, and the current batch size. 
These progress features and source-conditioned statistics determine learned scores that adjust the batch-state and joint type-GPU log-probability weights, which are normalized before sampling the next batch. Sampled types and GPU counts then select the corresponding duration statistics and conditional centers to be used in Section~\ref{subsec:tdm_attributes}.

\subsubsection{Mixed Control} Mixed requests coordinate arrival and resource control using positive hourly task shares $\pi_h^A$ and submitted GPU-time shares $\pi_h^R$, with $\sum_h\pi_h^A=\sum_h\pi_h^R=1$. Arrival shares $\pi_h^A$ are calculated using Eq.~\eqref{eq:tdm_temporal_conditioning} with $\beta=0$. Resource shares $\pi_h^R$ are obtained by shifting the temporal profile of $\pi_h^A$ and normalizing it, allowing arrival and GPU-time demand peaks to coincide or separate.
%To obtain the resource shares $\pi_h^R$, we shift the same curve along the time axis and divide each hourly value by the sum over all hours. This shift allows the target peaks of task arrivals and GPU-time demand to occur together or at different times. GPU-time demand is attributed to the arrival hour using each task's full duration. 
Each task’s full GPU-time demand $G_iD_i$ is attributed to its arrival hour. A common target normalized intensity $u\geq1$ sets the hourly task target
\begin{equation}
\bar{N}_h=u\tau_A\pi_h^A
\label{eq:tdm_mixed_arrival_target}
\end{equation}
and the target mean GPU-time demand per task
\begin{equation}
\bar{\rho}_h=u\tau_R{\pi_h^R}/{\pi_h^A}.
\label{eq:tdm_mixed_resource_target}
\end{equation}
These targets specify total task volume $u\tau_A$ and task-weighted mean GPU time $u\tau_R$. Realized $s_A$ and $s_R$ are computed from generated tasks using \eqref{eq:extreme_intensities}. Mixed requests combine the arrival and resource controls using composition conditions and duration statistics obtained from training backgrounds. This constructs mixed-extreme workloads without requiring observed mixed-extreme windows as joint training examples.

\section{Workload Scenario Generation}
\label{sec:tdm}
% {\color{red}(add 1-2 sentence to summarize what are introduced in this section)}

The above section has introduced the extreme-scenario control module. This section presents the overall framework of TDM and the remaining hierarchical arrival generation and conditional task-attribute generation modules.
%This section presents the overall framework of TDM and details its extreme-scenario control, hierarchical arrival generation, and conditional task-attribute generation modules.

\subsection{Overview}
\label{subsec:tdm_overview}

As illustrated in Fig.~\ref{fig:framework}, TDM generates task sets $\mathcal{W}_T$ from historical context $\mathcal{H}_0$ and a scenario request. Following the arrival and resource conditions set in Section~\ref{subsec:tdm_control}, the arrival module generates hourly event counts, event times, and batch sizes, then expands events into tasks. The attribute module completes the task records that TDM uses to update the history and resource information for the next hour.
%Generation can continue beyond the evaluation window by setting new arrival and resource targets for subsequent windows. The completed generated workload is passed to scheduling replay together with the initial task state $\mathcal{S}_0$.
%The evaluation horizon comprises $H$ one-hour intervals, with $T=H\times1\,\mathrm{h}$ and $h=0,\ldots,H-1$. Each event $e$ is one batch of $m_e$ tasks arriving at $t_e$ relative to $t_0$. Thus, arrivals are represented as $\{(t_e,m_e)\}_{e=1}^{K}$, where $K=\sum_hK_h$ and $K_h$ is the hourly event count. Expanding event $e$ assigns $a_i=t_e$ and $e_i=e$ to its tasks, giving $N_T=\sum_e m_e$ and the arrival fields in Eq.~\eqref{eq:workload_representation}.

\subsection{Hierarchical Arrival Generation}
\label{subsec:tdm_arrival}

%The arrival module generates hourly event counts, followed by event times and batch sizes. The scenario conditions obtained previously regulate the number and temporal distribution of events, which are then expanded into task records.
The hierarchical arrival generation module generates hourly event counts, event times, and batch sizes under the scenario conditions obtained in Section~\ref{subsec:tdm_control}, then expands events into task records.

% \begin{figure}[!t]
%     \centering
%     \includegraphics[width=\columnwidth]{HEC.pdf}
%     \caption{Event count sampling and hourly allocation for non-empty windows.}
%     \label{fig:hourly_event_counts}
% \end{figure}

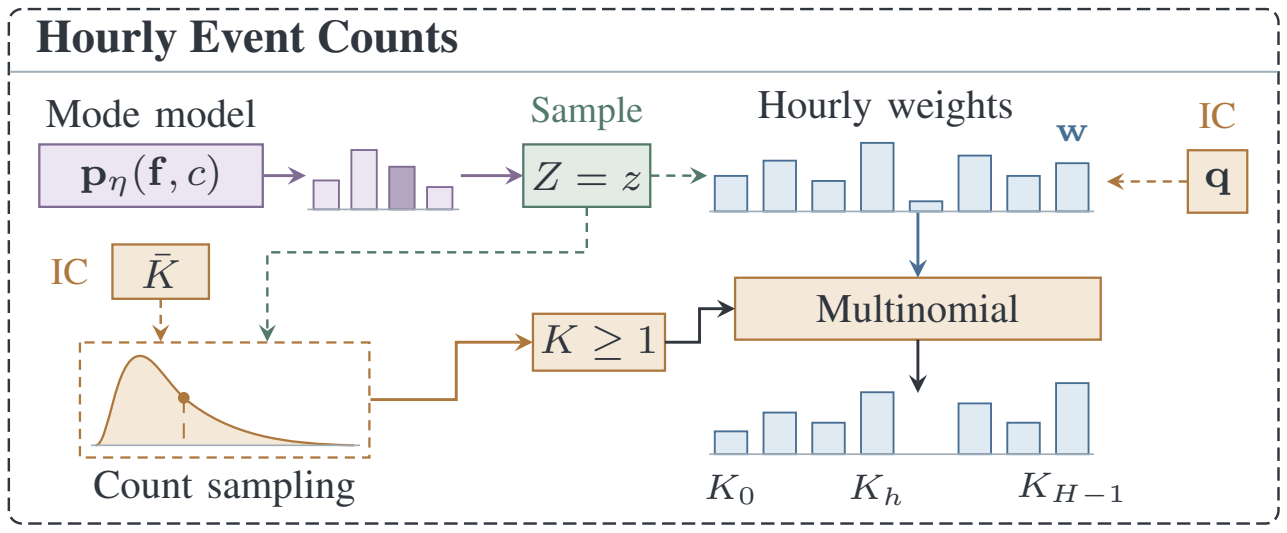
\begin{figure}[!htbp]
    \centering
    \begin{minipage}{0.95\linewidth}
        \centering
        % Use \input{HEC} inside a single-column figure. Requires tikz and graphicx.
\begingroup%
\definecolor{heInk}{HTML}{30363E}%
\definecolor{heGrid}{HTML}{A1ADB7}%
\definecolor{heBlue}{HTML}{486F93}%
\definecolor{heGreen}{HTML}{527969}%
\definecolor{heOrange}{HTML}{AE773D}%
\definecolor{heViolet}{HTML}{806B92}%
\definecolor{heBlueFill}{HTML}{E0EAF2}%
\definecolor{heGreenFill}{HTML}{E2ECE5}%
\definecolor{heOrangeFill}{HTML}{F4E9D8}%
\definecolor{heVioletFill}{HTML}{ECE6F2}%
% Both blue profiles have eight illustrated slots. Zero leaves an empty slot.
\def\heBars#1#2{%
  \foreach \height [count=\slot from 0] in {#2}{%
    \ifdim\height pt>0pt
      \draw[draw=heBlue,fill=heBlueFill,line width=.37pt]
        ({139+\slot*9.6},#1) rectangle ++(6.4,{-\height});
    \fi}
  \draw[draw=heGrid,line width=.33pt] (137.9,#1) -- (213.7,#1);}%
\resizebox{\linewidth}{!}{%
\begin{tikzpicture}[
  x=1pt,y=-1pt,>=stealth,
  every node/.style={outer sep=0pt,inner sep=0pt,align=center,text=heInk,
    font=\normalfont\fontsize{8}{8.7}\selectfont},
  he/title/.style={font=\normalfont\bfseries\fontsize{9.15}{9.75}\selectfont},
  he/note/.style={font=\normalfont\fontsize{7.4}{7.9}\selectfont},
  he/block/.style={line width=.45pt,minimum height=12.3pt},
  he/flow/.style={->,draw=heInk,line width=.57pt},
  he/condition/.style={->,line width=.48pt,dash pattern=on 1.8pt off 1.35pt}]
% Single-column frame and heading
\draw[draw=heInk,rounded corners=2.6pt,line width=.48pt,
  dash pattern=on 2.65pt off 1.25pt] (0,0) rectangle (250,101.3);
\draw[draw=heGrid,line width=.40pt] (.15,12.35) -- (249.85,12.35);
\node[he/title,anchor=west] at (5.3,6.15) {Hourly Event Counts};
%
% Mode probabilities -> categorical sample -> hourly weights
\node at (28,20.55) {Mode model};
\node[he/block,draw=heViolet,fill=heVioletFill,minimum width=44pt]
  (model) at (28,32.8) {$\mathbf{p}_{\eta}(\mathbf{f},c)$};
\foreach \xx/\height/\shade in
  {60/5.7/heVioletFill,67.45/11.7/heVioletFill,74.9/8.4/heViolet!60!white,
   82.35/4.4/heVioletFill}{
  \draw[draw=heViolet,fill=\shade,line width=.37pt]
    (\xx,39.45) rectangle ++(5.0,{-\height});}
\draw[draw=heGrid,line width=.33pt] (58.8,39.45) -- (88.7,39.45);
\draw[he/flow,draw=heViolet] (model.east) -- (58.5,32.8);
\node[he/note,text=heGreen] at (113.8,20.55) {Sample};
\node[he/block,draw=heGreen,fill=heGreenFill,minimum width=25pt]
  (mode) at (113.8,32.8) {$Z=z$};
\draw[he/flow,draw=heViolet] (89.0,32.8) -- (mode.west);
\draw[he/condition,draw=heGreen] (mode.east) -- (137.5,32.8);
\node at (172.65,19.6) {Hourly weights};
\heBars{39.85}{7,10,6,13.5,2,11,7,9.5}
\node[he/note,text=heBlue] at (209.4,24.4) {$\mathbf{w}$};
\node[he/note,text=heOrange] at (238.0,21.0) {IC};
\node[he/block,draw=heOrange,fill=heOrangeFill,minimum width=11.7pt]
  (weights) at (238.0,33.95) {$\mathbf{q}$};
\draw[he/condition,draw=heOrange] (weights.west) -- (216.2,33.95);
%
% Positive total count: inputs from IC and from the sampled mode
\node[he/note,text=heOrange] at (12,51.7) {IC};
\node[he/block,draw=heOrange,fill=heOrangeFill,minimum width=19pt,minimum height=10.7pt]
  (target) at (29.9,51.7) {$\bar K$};
\draw[draw=heOrange,line width=.45pt,dash pattern=on 2pt off 1.4pt]
  (14,65.65) rectangle (71.0,88.3);
\draw[he/condition,draw=heOrange] (target.south) -- (29.9,65.5);
\draw[he/condition,draw=heGreen] (mode.south) -- (113.8,47.9)
  -- (50.9,47.9) -- (50.9,65.5);
% Count-sampling density and the marked sample on its descending side.
\path[draw=heOrange,fill=heOrangeFill,line width=.45pt]
  (17.1,85.9) .. controls (19.8,85.9) and (20.8,68.3) .. (25.8,68.3)
  .. controls (28.4,68.3) and (30.4,72.5) .. (34.45,76.55)
  .. controls (43.4,84.0) and (54.1,85.65) .. (68.0,85.9);
\draw[draw=heGrid,line width=.32pt] (16.2,85.9) -- (69.15,85.9);
\draw[draw=heOrange,line width=.4pt,densely dashed] (34.45,76.55) -- (34.45,85.9);
\fill[heOrange] (34.45,76.55) circle[radius=1.15pt];
\node at (42.5,94.35) {Count sampling};
\node[he/block,draw=heOrange,fill=heOrangeFill,minimum width=26pt,minimum height=11.2pt]
  (count) at (116.2,65.6) {$K\geq 1$};
\draw[he/flow,draw=heOrange] (71.2,76.9) -- (88.1,76.9)
  -- (88.1,65.6) -- (count.west);
%
% The total and the hourly allocation both feed the multinomial draw.
\node[he/block,draw=heOrange,fill=heOrangeFill,minimum width=72pt,minimum height=12.2pt]
  (multi) at (179,59.0) {Multinomial};
\draw[he/flow] (count.east) -- (136.0,65.6) -- (136.0,59.0) -- (multi.west);
\draw[he/flow,draw=heBlue] (179,40.1) -- (multi.north);
\draw[he/flow] (multi.south) -- (179,75.6);
\heBars{87.65}{4.5,8.2,6.2,12.2,0,10,6.2,14}
\node[he/note] at (142.2,94.65) {$K_{0}$};
\node[he/note] at (171.0,94.65) {$K_{h}$};
\node[he/note] at (209.4,94.65) {$K_{H-1}$};
\end{tikzpicture}%
}%
\endgroup
    \end{minipage}
    \caption{Event count sampling and hourly allocation for non-empty windows.}
    \label{fig:hourly_event_counts}
\end{figure}

\subsubsection{Event Counts and Hourly Allocation}

%At the window level, the total event count is sampled and allocated to individual hours, as illustrated in Fig.~\ref{fig:hourly_event_counts}.
Training windows are grouped into activity modes according to their arrival characteristics. For each non-empty mode $z$, TDM estimates the mean $\mu_{K,z}$ and standard deviation $\sigma_{K,z}$ of log event counts, together with active-hour patterns and hourly batch-size distributions.
%from the corresponding training windows. The active-hour patterns and hourly batch-size distributions are also estimated from these windows. 
A conditional model $\mathbf p_{\eta}(\mathbf f,c)$ is trained to predict mode selection probabilities from historical and calendar features $\mathbf f$ and request type $c$, where $\eta$ denotes its parameters.

As shown in Fig.~\ref{fig:hourly_event_counts}, generation first samples a mode $Z=z$ from these probabilities. The 24~h model includes a separate empty-window mode with $K = 0$. For a non-empty mode, the event count is sampled as
\begin{equation}
K=
\max\left\{
1,\operatorname{round}
\left[
\exp\left(\mu_{K,z}+\sigma_{K,z}\epsilon_K\right)
\right]
\right\},
\label{eq:tdm_event_count}
\end{equation}
where $\epsilon_K\sim\mathcal N(0,1)$ and $\operatorname{round}[\cdot]$ rounds to the nearest integer. For a selected mode, we first determine the hourly weights based on its estimated active-hour patterns, then introduce random variation and normalize the weights to obtain $\mathbf w=(w_0,\ldots,w_{H-1})$. Hourly counts then follow
\begin{equation}
(K_0,\ldots,K_{H-1})
\sim\operatorname{Multinomial}(K,\mathbf w).
\label{eq:tdm_hourly_allocation}
\end{equation}
The multinomial sampling rule assigns each of the $K$ events to hour $h$ with probability $w_h$, ensuring $\sum_h K_h=K$.

When IC specifies a target event count $\bar K$, the model sets $\mu_{K,z}=\log\bar K-\sigma_{K,z}^{2}/2$ while keeping $\sigma_{K,z}$ unchanged. This gives the continuous pre-rounding sample mean $\bar K$. To control the hourly distribution, IC converts the target hourly task shares provided by TC into event probabilities $\mathbf q$ using the estimated mean batch sizes $\bar m_h$. These probabilities then replace the base weights $\mathbf w$ in the multinomial allocation \eqref{eq:tdm_hourly_allocation}.

% Alternatively, the model can directly sample each hourly event count $K_h$ from a training-derived count distribution selected according to historical conditions, without first sampling and allocating the total count $K$. When hourly task targets $\bar N_h$ are specified, the ratio $\bar N_h/\bar m_h$ is used to calibrate the scale of these hourly distributions.

\subsubsection{Event Times and Batch Sizes}

For each hour with $K_h>0$, TDM progressively recovers discrete batch sizes using a MASK schedule and generates continuous event times through Gaussian diffusion. During training, batch-size marks are progressively masked, and a prediction head learns to recover them using weighted cross-entropy~\cite{austin2021structured}.

Batch-size sampling follows the conditioning structure of the generation process. For O and A requests, the window-level arrival plan uses mode-specific hourly batch-size distributions, consistent with the mean batch sizes $\bar m_h$ used for event-count calibration. For R and M requests, batch sizes are instead recovered using the learned prediction head under the updated hourly context, supporting sequential generation alongside resource control. Both paths follow the same MASK schedule, which progressively reveals batch sizes and uses the recovered values to condition event-time denoising.

The event-time diffusion is conditioned on the current batch-size marks and hourly features~\cite{ho2020denoising}. A normalized event position $u_e\in(0,1)$ within each hour is transformed to $y_e^{(0)}=\log[u_e/(1-u_e)]$. For the vector $\mathbf y_h^{(0)}$ of event coordinates in hour $h$, the forward process is
%Collecting the event coordinates in hour $h$ gives the vector $\mathbf y_h^{(0)}$, to which Gaussian noise is added during training:
\begin{equation}
\mathbf y_h^{(k)}
=
\sqrt{\bar\alpha_k^A}\mathbf y_h^{(0)}
+
\sqrt{1-\bar\alpha_k^A}\boldsymbol\epsilon_h,
\label{eq:tdm_time_forward}
\end{equation}
where $k$ is the diffusion step, $\boldsymbol\epsilon_h\sim\mathcal N(\mathbf0,\mathbf I)$ is standard Gaussian noise, and $\bar\alpha_k^A$ controls the balance between the original coordinates and the noise. The time denoiser uses the $v$-prediction parameterization~\cite{salimans2022progressive}, which combines the clean coordinates and Gaussian noise into the following training target:
\begin{equation}
\mathbf v_h^{(k)}
=
\sqrt{\bar\alpha_k^A}\boldsymbol\epsilon_h
-
\sqrt{1-\bar\alpha_k^A}\mathbf y_h^{(0)}.
\label{eq:tdm_time_target}
\end{equation}
The time denoising network $v_{\theta_A}$ predicts $\widehat{\mathbf v}_h^{(k)}$ from the noisy coordinates, current batch size marks $\mathbf m_h^{(k)}$, diffusion step $k$, and hourly historical and calendar features $\mathbf f_h$. Attention across events within the same hour allows each time prediction to use information from other events. The network parameters $\theta_A$ are trained with the time denoising loss, which averages squared prediction errors over the events in the current hour:
\begin{equation}
\mathcal L_{\mathrm{time}}
=
\mathbb E\left[
\frac{1}{K_h}
\left\|
\widehat{\mathbf v}_h^{(k)}-\mathbf v_h^{(k)}
\right\|_2^2
\right].
\label{eq:tdm_time_loss}
\end{equation}

During generation, each hour with $K_h>0$ starts with $K_h$ Gaussian time coordinates and $K_h$ MASK batch-size marks. At each reverse step, the masking schedule determines which remaining MASK marks are revealed. Their batch sizes are sampled from the distributions specified by the selected generation path and remain fixed after recovery. Meanwhile, the time coordinates are progressively denoised using the current batch-size marks, including any remaining MASK tokens. The final coordinate $\widehat y_e^{(0)}$ is then converted into the submission time
\begin{equation}
t_e=
\left(
h+\frac{1}{1+\exp[-\widehat y_e^{(0)}]}
\right)\Delta,
\label{eq:tdm_time_decode}
\end{equation}
where $\Delta=1\,\mathrm h$. Each event $e$ is then expanded into $m_e$ tasks sharing arrival time $a_i=t_e$ and event identifier $e_i=e$. The next module generates their remaining attributes.

\subsection{Conditional Task-Attribute Generation}
\label{subsec:tdm_attributes}

Given the arrival time $a_i$ and submission event $e_i$ of each task, the conditional task-attribute generation module generates its type $\ell_i$, GPU count $G_i$, full execution duration $D_i$, and average power $P_i$ to complete the task record.

\subsubsection{Joint Sampling of Task Types and GPU Counts}

%TDM first selects a joint distribution of task type and GPU count for each submission event, then samples task attributes from that distribution. 
For event $e$, the feature vector $\mathbf f_e$ contains historical information, batch size, and task composition conditions. These features determine the selection probabilities over conditional joint type-GPU distributions estimated from training data.
%These features determine the selection probabilities and conditional distributions estimated from training data.
Let $z_e$ index the selected distribution $q_{z_e}$. For each task in event $e$, the probability of a candidate attribute pair is
\begin{equation}
\Pr\!\left(
\ell_i=\ell,G_i=g \mid z_e,\mathbf f_e
\right)
=
q_{z_e}\!\left(\ell,g\mid\mathbf f_e\right).
\label{eq:tdm_type_gpu_sampling}
\end{equation}
Here, $\ell$ and $g$ denote a candidate task type and GPU count. Tasks within the same event share this distribution but can receive different attributes. The event state $z_e$ describes task composition and differs from the window activity mode $Z$ in Section~\ref{subsec:tdm_arrival}.

\subsubsection{Duration and Power Generation}

The model first selects a zero or positive duration. The zero branch sets $D_i=0$, and the positive branch combines a history-dependent baseline with a diffusion-generated deviation.
%For a positive duration, historical information provides a baseline, and diffusion generates a random deviation from that baseline.

Source-Conditioned Statistics (SCS) are computed from training hours matched by clock time and arrival volume. Under resource control, source selection also considers the expected GPU time response. 
Positive-duration tasks are grouped by type and GPU count to estimate the mean duration, the log-duration mean and spread, and the statistical reliability.
%Tasks are grouped by type and GPU count, and only records with positive durations are used. Each group provides the mean duration, the mean and spread of log durations, and statistical reliability. 
For groups with few samples, these estimates are combined by weighted averaging with statistics from the same task type and similar GPU counts. Scale and Shape Factorization (SSF) separately encodes absolute arrival volume and relative event, resource, and temporal structure. The SCS statistics and SSF features are combined with task attributes and historical features to form the duration condition vector $\mathbf c_i^D$, allowing duration generation to account for both historical duration patterns and workload characteristics.

For positive-duration tasks, the model generates deviations from a conditional duration center rather than directly generating execution durations. Let $b_i=(\ell_i,G_i)$. The transform $\mathcal T_{b_i}$ normalizes duration by an upper bound for the corresponding task type and GPU band, then applies a numerically stabilized logit transform. The bound is determined from training data and fixed during generation. The conditional center in the transformed space is
\begin{equation}
\mu_i
=
(1-\rho_i)c_i^{\mathrm{src}}
+
\rho_i c_i^{\mathrm{prev}}
+
m_r
+
\Delta_i.
\label{eq:tdm_duration_center}
\end{equation}
The source reference is $c_i^{\mathrm{src}}=\mathcal T_{b_i}(\bar D_{b_i}^{\mathrm{src}})$, where $\bar D_{b_i}^{\mathrm{src}}$ is the mean positive duration of the group in the selected historical data. If the preceding task has the same type and GPU count and a positive duration, $c_i^{\mathrm{prev}}$ is its transformed duration and $\rho_i$ is a learned mixing weight; otherwise, $\rho_i=0$.

For positive-duration training tasks, $m_r$ and $\sigma_r$ are the weighted mean and standard deviation of the deviations $\mathcal T_{b_i}(D_i)-[(1-\rho_i)c_i^{\mathrm{src}}+\rho_i c_i^{\mathrm{prev}}]$, respectively. During diffusion training, $\Delta_i=0$. The standardized residual, which serves as the clean training target for diffusion, is
\begin{equation}
r_i^{(0)}
=
\frac{\mathcal T_{b_i}(D_i)-\mu_i}{\sigma_r}.
\label{eq:tdm_duration_residual}
\end{equation}

During training, Gaussian noise is added to the standardized residual of each observed task:
\begin{equation}
r_i^{(k)}
=
\sqrt{\bar\alpha_k^D}\,r_i^{(0)}
+
\sqrt{1-\bar\alpha_k^D}\,\epsilon.
\label{eq:tdm_duration_forward}
\end{equation}
Here, $k$ is the diffusion step, $\epsilon\sim\mathcal N(0,1)$ is standard normal noise, and $\bar\alpha_k^D$ controls how much original information is retained. The denoiser $f_{\theta_D}$ is trained to recover the original standardized residual $r_i^{(0)}$ from its noisy version $r_i^{(k)}$, diffusion step $k$, and condition vector $\mathbf c_i^D$. Its parameters $\theta_D$ are learned by minimizing
\begin{equation}
\mathcal L_D
=
\mathbb E
\left[
\left|
f_{\theta_D}
\left(r_i^{(k)},k,\mathbf c_i^D\right)
-
r_i^{(0)}
\right|^2
\right].
\label{eq:tdm_duration_loss}
\end{equation}

The center correction $\Delta_i$ is learned with the diffusion network frozen. Under resource or mixed control, it applies to tasks with large GPU allocations that satisfy the predecessor condition above. It uses group and batch information together with statistical reliability to adjust the center. The constraint $\Delta_i\leq0$ limits upward duration drift during sequential generation; otherwise, $\Delta_i=0$.

During generation, the model starts from standard Gaussian noise in the residual space. At each reverse step, the denoiser predicts the clean standardized residual to guide the next update. Iterative denoising yields the generated residual $\widehat r_i^{(0)}$. The model then restores its scale using $\sigma_r$, adds the conditional center $\mu_i$, and applies the inverse transform to obtain the execution duration:
\begin{equation}
D_i
=
\mathcal T_{b_i}^{-1}
\left(
\mu_i+\sigma_r\widehat r_i^{(0)}
\right).
\label{eq:tdm_duration_decode}
\end{equation}

Finally, a power model $g_P$, fitted to training task records, predicts log average power per GPU from type, GPU count, and duration. Adding a sampled log-power residual $\xi_i^P$ gives
%Finally, the power model $g_P$ uses task type, GPU count, and duration to predict the log of the average power per GPU during execution. Adding a sampled residual gives
\begin{equation}
P_i
=
G_i
\exp
\left[
g_P(\ell_i,G_i,D_i)+\xi_i^P
\right].
\label{eq:tdm_task_power}
\end{equation}
%where $g_P$ is fitted to training task records and $\xi_i^P$ is a sampled log-power residual. 
Generated power per GPU is constrained to the training range, and $P_i$ represents the average total power of the task's allocated GPUs. The generated task records update the historical context for subsequent hours.

Collecting the hourly task records shown in Fig.~\ref{fig:framework}(c) yields the generated task set $\mathcal{W}_T$. Each evaluation window takes the corresponding hourly prefix while retaining full task durations. Together with $\mathcal{S}_0$, these records support the energy management and impact analysis of grid-interactive data centers under different scenarios.
%task-level scheduling and power-demand replay of data centers under different operating rules, providing a basis for evaluating a broad range of data center--grid interaction scenarios.

% \begin{figure}
%     \centering
%     \includegraphics[width=1.0\linewidth]{SSF_SCS.pdf}
%     \caption{Scale and shape features and source-conditioned statistics used in duration generation.}
%     \label{fig:tdm_ssf_scs}
% \end{figure}

\section{Experiments}
\label{sec:experiments}

% {\color{red}(add 1-2 sentence to summarize what are introduced in this section)}
This section presents the experimental setup and evaluates the scenario generation quality, extreme-scenario control, and diversity through comparative and ablation studies. Finally, substation capacity planning and task-level replay demonstrate the necessity of the generated workloads.

\subsection{Experimental Setup}
\label{sec:tdm-setup}
\subsubsection{Dataset}
We use AcmeTrace's Seren trace, released by Shanghai AI Laboratory~\cite{hu2024characterization}, comprising 207,770 completed GPU tasks over 168 days from March to August 2023. It covers pretraining, supervised fine-tuning, evaluation, multimodal large language models (MLLMs), debugging, and other workloads. Failed and unfinished tasks are excluded.

\subsubsection{Baselines} 
We use two traditional methods as baselines. The conditional statistics (CS) method samples hourly arrivals using clock time and recent counts, then draws joint type-GPU-duration tuples. The continuous block bootstrap (BB) method resamples contiguous historical blocks, preserving their timing and attributes. Both methods control intensity through scenario-specific weighting and arrival replication.

\subsubsection{Setup}

Each method makes ten 24~h draws per background, using 50 shared backgrounds per scenario for distribution and control and 50 per family for diversity. TDM samples fresh noise with fixed weights. For A, Section~\ref{sec:tdm-e1} uses 500 standard TDM requests and Table~\ref{tab:tdm-extreme} uses 500 additional requests per method targeting the historical A intensity range on the same backgrounds. Both tables use the same TDM windows for R and M. The duration ablation in Table~\ref{tab:duration_ablation} uses the same 50 backgrounds, with paired requests and equal training budgets across variants. With O as the reference, A/R/M follow Eqs.~(\ref{eq:extreme_intensities})--(\ref{eq:extreme_regions}) with $\tau_A=5{,}129.5$ tasks and $\tau_R=261{,}777.72$ GPU$\cdot$s per task. All runs use 2,288 GPUs with warm-start, non-preemptive first-come, first-served (FCFS) scheduling. Five-minute averages of total estimated task power plus 60~W per idle GPU approximate information technology (IT) power.

\subsection{Generated Workload Characteristics}
\label{sec:tdm-e1}

\begin{figure*}[!ht]
\centering
\includegraphics[width=\textwidth]{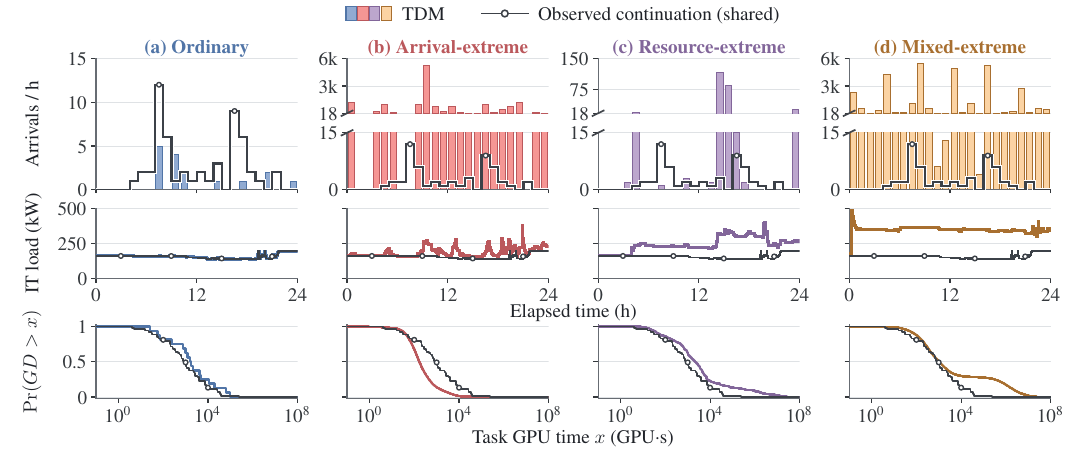}
\caption{Illustrative 24 h workloads generated from a common background: hourly arrivals, arrival detail, IT-power proxy based on aggregate GPU power, and full task GPU-time survival. Black curves with circular markers show the recorded continuation.}
\label{fig:tdm-scenarios}
\end{figure*}

We first characterize the task-level structures and IT load patterns produced by different scenario controls. Table~\ref{tab:tdm-cases} reports the average task count $N_T$, mean full task GPU time $\overline{GD}$, submitted service demand $U$, and within-window execution $X$ across 24~h windows, with $\overline{GD}$ evaluated on non-empty windows. $U$ includes the full GPU time of submitted tasks even when execution extends beyond the window, whereas $X$ counts only execution within it. Fig.~\ref{fig:tdm-scenarios} illustrates four generated workloads under the same initial background and scheduler, with the recorded continuation for comparison.

\begin{table}[!htbp]
\caption{Mean 24-h Workload Statistics by Scenario.}
%\caption{24-h workload means. Ordinary rows weight 43 shared initial states equally.}
\label{tab:tdm-cases}
\centering\footnotesize
\setlength{\tabcolsep}{3.6pt}
\begin{tabular}{lrrrr}
\toprule
Scenario & $N_T$ (tasks) & $\overline{GD}$ (GPU$\cdot$h) & $U$ (GPU$\cdot$h) & $X$ (GPU$\cdot$h)\\
\midrule
Ordinary (Real) & 1,035.9 & 7.9 & 6,517.6 & 3,354.4\\
Ordinary (TDM) & 941.2 & 6.2 & 6,040.2 & 2,680.9\\
Arrival (TDM) & 11460.0 & 2.5 & 27945.7 & 8808.4\\
Resource (TDM) & 2537.6 & 519.5 & 1,125,010.4 & 24,177.9\\
Mixed (TDM) & 25,431.9 & 353.5 & 9,056,430.3 & 31,128.6\\
\bottomrule
\end{tabular}
\vspace{2pt}
\begin{minipage}{0.98\textwidth}
\footnotesize
\textit{Note:} This table gives the results over the 43 ordinary shared backgrounds.
\end{minipage}
\end{table}

As shown in Table~\ref{tab:tdm-cases}, ordinary generation provides a reference for extreme scenarios, with the task count, mean task GPU time, submitted demand, and within-window execution close to the observed values for the real ordinary cases. Arrival control increases the average task count from 941.2 to 11,460.0, producing frequent arrival bursts and intermittent IT load peaks in Fig.~\ref{fig:tdm-scenarios}(b). In contrast, resource control raises the mean full task GPU time to 519.5 GPU$\cdot$h, resulting in sustained IT load despite fewer arrivals. Mixed control combines both characteristics, achieving the highest average task count, submitted service demand, and within-window execution. These results show that the proposed TDM can distinguish arrival-driven peaks from prolonged resource occupancy and their combination, rather than treating extreme computing demand as a single power profile characteristic. This enables a more comprehensive analysis of grid-interactive data center operation.

%These differences indicate that extreme computing demand can arise from distinct mechanisms, with frequent arrivals creating intermittent load peaks and long-running tasks sustaining elevated resource occupancy. Moreover, combining arrival and resource extremes produces more complex operating conditions involving both temporal fluctuations and persistent demand. These results demonstrate that TDM can generate various forms of extreme computing workloads with distinct task structures and IT load patterns, supporting comprehensive grid capacity and flexibility assessments.

\subsection{Quality of Generated Workloads}
\label{sec:Distribution}

We further evaluate the quality of the generated workloads using the following metrics:
\begin{itemize}
\item \emph{Whole-window distributional fidelity $Q$} measures how closely generated workloads match the reference distribution in task composition, arrival patterns, and their associations, using the energy statistic~\cite{tdmSzekely2013},
\begin{equation}
Q=2\mathbb{E}\|X-Y\|_2
-\mathbb{E}\|X-X'\|_2
-\mathbb{E}\|Y-Y'\|_2,
\end{equation}
where $X$ and $Y$ are generated and reference 218-dimensional descriptors, and primes denote independent draws. Composition, arrival, and association blocks are training-standardized and equally weighted. A lower $Q$ indicates better distributional agreement.
\item \emph{Shape coverage} is the fraction of reference windows within training-calibrated radii of generated windows, averaged equally across groups. References comprise 382 ordinary windows. Higher coverage indicates broader structural representation.
\item \emph{Conditional-duration accuracy} is measured by the continuous ranked probability score (CRPS)~\cite{tdmGneiting2007},
\begin{equation}
\operatorname{CRPS}(F,y)=\int_{-\infty}^{\infty}
\bigl(F(z)-\mathbf{1}\{y\le z\}\bigr)^2\,dz,
\end{equation}
where $F$ is the predictive CDF and $y$ is the observation. We evaluate CRPS on $\log(1+D)$ and $D/3600$, and tail CRPS
on the log-scale upper tail above each group’s training 95th percentile. Evaluation uses 2,564 positive-duration conditions across 14 non-MLLM type/GPU groups, 128 draws per condition, and fixed normalized group weights. CS and BB use their native ordinary sampling laws conditioned on type/GPU and positive duration. Lower CRPS indicates more accurate conditional duration distributions.
\item \emph{Attainment rate} measures the percentage of generated workloads satisfying the requested extreme conditions: $s_A(\mathcal{W}_T)\geq1$ for A, $s_R(\mathcal{W}_T)\geq1$ for R, and both conditions for M.
\end{itemize}

% Across methods, $Q$ uses non-empty O outputs with $s_A,s_R<1$, all R outputs with $s_R\geq1$, and supported-arrival outputs in the reference-supported group with $1\leq s_A<2$, $s_R<1$, and at least 49 task arrivals in the 6~h before window start. The number of eligible outputs is reported as \emph{Scored windows}. Attainment and intensity medians use all 500 outputs.

Attainment rates and median intensities use all 500 outputs per request type, whereas $Q$ and shape coverage use only outputs with comparable real references, counted as \emph{Scored windows}. For O, we use non-empty outputs with $s_A, s_R < 1$, split into lower- and higher-activity groups by the training median of the arrival count in the preceding 6~h, and average both metrics equally over the two groups. For A, we use higher-activity outputs with $1 \le s_A < 2$ and $s_R < 1$, the range covered by the 20 real reference windows. For R, we use all outputs with $s_R \ge 1$.

%For each method, $Q$ is computed separately for O, R, and A. For O, we use non-empty outputs with $s_A,s_R<1$ and average both $Q$ and shape coverage equally across two groups defined by the training median of the preceding 6~h arrival count. For R, we use all outputs with $s_R\geq1$. For A, we use outputs with $1\leq s_A<2$ and $s_R<1$ from the higher-activity group, matching the 20 reference windows. \emph{Scored windows} reports the number of eligible outputs. Attainment rates and median intensities use all 500 outputs per scenario type.

% Within the scored ordinary-workload groups in Table~\ref{tab:tdm-comparison}, TDM achieves the lowest $Q$ and highest shape coverage. 
For ordinary scenarios (O), Table~\ref{tab:tdm-comparison} shows that TDM achieves the highest shape coverage, a lower $Q$, and the lowest log-scale, hour-scale, and tail CRPS, indicating improved conditional-duration accuracy across different scales. These results demonstrate that TDM better preserves observed workload characteristics at both window and task levels.

\begin{table}[!htbp]
\centering
\begin{threeparttable}
\caption{Ordinary-workload fidelity and conditional-duration accuracy.}
\label{tab:tdm-comparison}
\footnotesize
\setlength{\tabcolsep}{5pt}
\renewcommand{\arraystretch}{1.12}
\begin{tabular}{@{}l@{\hspace{20pt}}c@{\hspace{20pt}}c@{\hspace{20pt}}c@{}}
\toprule
Metric & TDM & CS & BB \\
\midrule
$Q\downarrow$ & \textbf{0.367} & 0.534 & 0.372 \\
Shape coverage (\%)$\uparrow$ & \textbf{40.790} & 28.145 & 35.808 \\
Scored windows & 458/500 & 499/500 & 496/500 \\
\midrule
Log-CRPS$\downarrow$ & \textbf{0.548} & 0.775 & 0.780 \\
CRPS (h)$\downarrow$ & \textbf{0.542} & 0.573 & 0.577 \\
Tail CRPS$\downarrow$ & \textbf{0.045} & 0.046 & 0.047 \\
\bottomrule
\end{tabular}
% \begin{tablenotes}
% \footnotesize
% \item[1] Number of generated windows used to compute $Q$ and shape coverage out of 500 ordinary requests per method.
% \end{tablenotes}
\end{threeparttable}
\end{table}

\begin{table*}[!tb]
\caption{Fidelity, attainment, and intensity of 24-h extreme requests.}
\label{tab:tdm-extreme}
\centering\footnotesize
\begin{tabular*}{\textwidth}{@{\extracolsep{\fill}}l*{9}{c}@{}}
\toprule
 & \multicolumn{3}{c}{Arrival extreme (A)} & \multicolumn{3}{c}{Resource extreme (R)} & \multicolumn{3}{c}{Mixed extreme (M)} \\
\cmidrule(lr){2-4}\cmidrule(lr){5-7}\cmidrule(l){8-10}
Metric & TDM & CS & BB & TDM & CS & BB & TDM & CS & BB \\
\midrule
$Q\downarrow$ & 0.182 & 0.385 & \textbf{0.180} & \textbf{1.551} & 1.815 & 3.654 & \textemdash & \textemdash & \textemdash \\
Attainment (\%)$\uparrow$ & \textbf{92.4} & 85.2 & 64.6 & 99.2 & \textbf{100.0} & \textbf{100.0} & \textbf{100.0} & \textbf{100.0} & \textbf{100.0} \\
Scored windows & 301/500 & 278/500 & 183/500 & 496/500 & 500/500 & 500/500 & \textemdash & \textemdash & \textemdash \\
Median $s_A$ & 1.308 & 1.264 & 1.203 & 0.363 & 0.312 & 2.309 & 4.836 & 3.123 & 2.313 \\
Median $s_R$ & 0.007 & 0.017 & 0.017 & 4.701 & 7.792 & 91.688 & 4.606 & 7.856 & 91.588 \\
\bottomrule
\end{tabular*}
\vspace{2pt}
\begin{minipage}{0.98\textwidth}
\footnotesize
\textit{Note:} $Q$ is not reported for M because the historical dataset contains no mixed-extreme reference windows.
\end{minipage}
\end{table*}

For extreme scenarios (A/R/M), Table~\ref{tab:tdm-extreme} shows that TDM achieves higher A attainment than both baselines with $Q$ close to BB, and the lowest $Q$ for R with 99.2\% attainment. These results indicate that TDM can reliably generate the requested extremes while maintaining competitive distributional agreement with available reference workloads.

Moreover, the intensity statistics  in Table~\ref{tab:tdm-extreme} further validate the extreme control quality. Under R requests, TDM achieves median intensities of $s_A=0.363$ and $s_R=4.701$, whereas BB produces $s_A=2.309$ and $s_R=91.688$. This indicates that TDM can increase per-task resource demand without necessarily producing an arrival extreme, allowing more targeted resource control. For M requests, TDM achieves 100\% attainment with median intensities of $s_A=4.836$ and $s_R=4.606$, demonstrating effective joint control of arrival volume and resource demand. 
%Overall, TDM combines distributional accuracy with reliable and differentiated extreme-scenario control.

\subsection{Extreme Scenario Diversity}
\label{sec:diversity}

%A high request attainment rate does not necessarily imply diverse extreme workload patterns. To evaluate this distinction, each scenario family is divided into ten subtypes combining five intensity levels with two temporal patterns. These patterns represent demand concentration for A/R and arrival--resource alignment for M. We report extreme-subtype coverage $\mathrm{ESC}_{10}(10)$ over ten attempts per background and pooled subtypes across backgrounds. Detailed definitions and calculations are provided in Appendix~\ref{app:extreme-diversity}. As shown in Table~\ref{tab:tdm-extreme-diversity}, TDM achieves the highest extreme-subtype coverage across all three scenario families, reaching 60.0\%, 52.8\%, and 30.0\% for A, R, and M, respectively. Across all backgrounds, TDM covers all ten A and R subtypes and four M subtypes, exceeding both baselines under the same generation budget. Fig.~\ref{fig:tdm-comparison} further shows that TDM covers both temporal morphologies across all five severity bands for A and R. In contrast, CS concentrates its R scenarios in intermediate severity bands, while BB primarily generates highly resource-intensive but dispersed workloads. For M, both baselines are concentrated in higher-alignment subtypes, whereas TDM covers both alignment classes. These results show that satisfying extreme conditions alone does not guarantee scenario diversity. By controlling intensity and temporal structure, TDM generates a broader range of extreme workload patterns, providing more varied stress conditions for grid capacity and flexibility assessments.

A high request attainment rate does not necessarily imply diverse extreme workload patterns.
To evaluate this distinction, each scenario family is divided into ten subtypes combining five severity bands with two temporal patterns. Severity is measured by $s_A$ for A, $s_R$ for R, and $\min\{s_A,s_R\}$ for M, since M requires both thresholds to be met. The two temporal patterns represent demand concentration for A/R and arrival-resource alignment for M. We then measure diversity with two metrics: the extreme-subtype coverage $\mathrm{ESC}_{10}(10)$, i.e., the average percentage of the ten subtypes reached within ten attempts from a single background, and the pooled subtype count, i.e., the number of distinct subtypes reached across all backgrounds. Higher values of both indicate greater diversity. Detailed definitions and calculations of these metrics are provided in Appendix~\ref{app:extreme-diversity}. 

\begin{figure}[!htbp]
\centering
\includegraphics[width=0.8\linewidth]{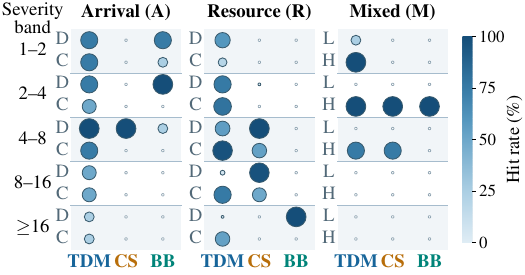}
\caption{Extreme-subtype coverage at 24 h. Circle size and color indicate coverage across backgrounds. D/C denote dispersed/concentrated demand; L/H denote lower/higher arrival-resource alignment.}
\label{fig:tdm-comparison}
\end{figure}

Table~\ref{tab:tdm-extreme-diversity} shows that TDM achieves the highest extreme-subtype coverage and pooled subtype count for all three scenario families under the same generation budget. Fig.~\ref{fig:tdm-comparison} further shows that TDM covers both temporal morphologies across all five severity bands for A and R. In contrast, CS concentrates its R scenarios in intermediate severity bands, while BB's R outputs concentrate in a single high-intensity, temporally dispersed subtype. For M, both baselines are concentrated in higher-alignment subtypes, whereas TDM covers both alignment classes. In general, TDM generates a broader range of extreme workload patterns.
%, providing more varied stress conditions for grid capacity and flexibility assessments.

\begin{table}[!htbp]
\caption{Extreme-scenario diversity at 24 h with ten attempts per background.}
\label{tab:tdm-extreme-diversity}
\centering
\footnotesize
\setlength{\tabcolsep}{5pt}
\renewcommand{\arraystretch}{1.10}
\begin{tabular}{lcccccc}
\toprule
 & \multicolumn{3}{c}{$\mathrm{ESC}_{10}(10)$ (\%)$\uparrow$}
 & \multicolumn{3}{c}{Pooled subtypes $\uparrow$}\\
\cmidrule(lr){2-4}\cmidrule(lr){5-7}
Scenario & TDM & CS & BB & TDM & CS & BB\\
\midrule
Arrival (A) & \textbf{60.0} & 10.0 & 22.6 &
\textbf{10} & 1 & 4\\
Resource (R) & \textbf{52.8} & 30.4 & 10.0 &
\textbf{10} & 5 & 1\\
Mixed (M) & \textbf{30.0} & 17.6 & 10.0 &
\textbf{4} & 2 & 1\\
\bottomrule
\end{tabular}
\end{table}

\subsection{Ablation Study}
\label{sec:IV-E}

Next, we conduct an ablation study to show the contribution of each component of TDM.

\subsubsection{Duration Diffusion Model Design}

We assess the contributions of SSF and SCS to resource-intensity control by removing each component separately. As shown in Table~\ref{tab:duration_ablation}, removing SSF increases the unmet-request rate from 0.8\% to 5.0\% for R and from 0\% to 2.4\% for M. Removing SCS raises these rates to 5.4\% and 7.2\%, respectively. The A unmet-request rate remains at 7.6\% across all variants. These results demonstrate that both components improve resource control, with source-specific duration statistics being particularly important for mixed extremes.

\begin{table}[!htbp]
\centering
\caption{Unmet-request rates (\%) for duration diffusion design ablations. Lower is better.}
\label{tab:duration_ablation}
\begin{tabular}{lccc}
\toprule
Method & Arrival (\%) & Resource (\%) & Mixed (\%) \\
\midrule
Full     & 7.6 & \textbf{0.8} & \textbf{0.0} \\
w/o SSF  & 7.6 & 5.0 & 2.4 \\
w/o SCS  & 7.6 & 5.4 & 7.2 \\
\bottomrule
\end{tabular}
\end{table}

\subsubsection{Arrival-Control Mechanisms}

Arrival generation requires control of both arrival intensity and temporal concentration. We isolate the contributions of IC and TC by removing each component separately while keeping the pretrained weights fixed, using eight shared backgrounds with ten paired requests each. We compute arrival concentration ($\mathrm{HHI}_A$) and extreme-subtype coverage as defined in Appendix~\ref{app:extreme-diversity}. As shown in Fig.~\ref{fig:arrival-mechanism-ablation}, extreme-subtype coverage falls from 57.5\% to 27.5\% without IC and 45.0\% without TC.
%the full model achieves 57.5\% extreme-subtype coverage, which decreases to 27.5\% without IC and 45.0\% without TC. 
Without IC, the model never
reaches $s_A\geq4$, indicating its importance for generating high-intensity arrival extremes. 
%Removing IC prevents the model from reaching $s_A\geq4$, indicating its importance for generating high-intensity arrival extremes. 
Without TC, the model retains a broad intensity range but produces only low-concentration patterns. These results demonstrate that IC controls the attainable arrival intensity, while TC enables diverse temporal patterns. Their combination allows TDM to cover a wider range of arrival-extreme subtypes.

\begin{figure}[!htbp]
\centering
\includegraphics[width=\columnwidth]{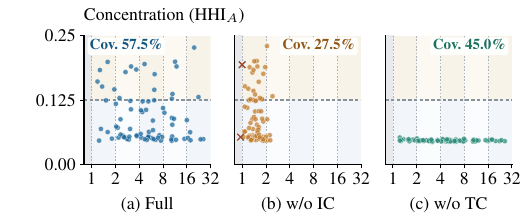}
\caption{Arrival-control ablation at 24~h. Points show generated workloads across five severity bands and two concentration classes. Cov. denotes extreme-subtype coverage, and crosses indicate unmet arrival thresholds.}
\label{fig:arrival-mechanism-ablation}
\end{figure}

\subsection{Value of Generated Scenarios to Power Grid Analysis}
\label{sec:tdm-grid-capacity}

%\subsection{Capacity Selection and Validation}

\begin{figure}[!htbp]
    \centering
    \begin{minipage}{0.95\linewidth}
        \centering
        \input{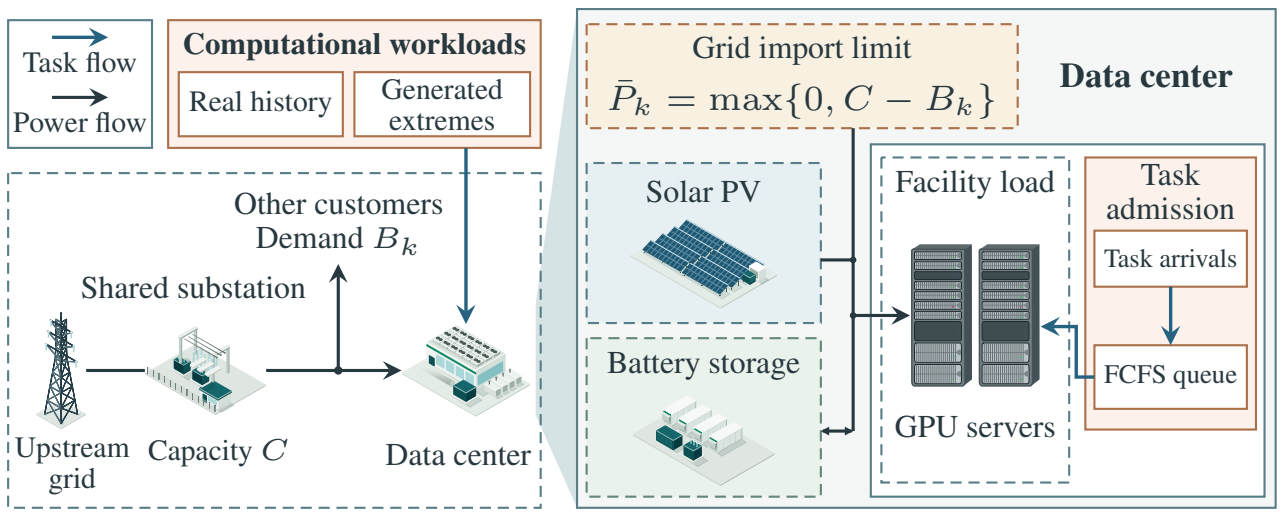}
    \end{minipage}
    \caption{Data center with on-site solar PV and battery storage connected to a shared substation under a time-varying grid import limit.}
    \label{fig:flex-interconnection}
\end{figure}

Finally, we evaluate the value of the generated extreme workload scenarios to power grid analysis. As shown in Fig. \ref{fig:flex-interconnection}, we consider the sizing problem of the power substation that the data center connects to. 
The detailed parameters and models used are provided in Appendix \ref{app:grid-capacity-model}. We compare four planning datasets: the real workload history alone, and the history augmented with 100 windows per extreme type generated by CS, BB, or TDM. We consider candidate capacities ranging from 3.50 to 5.00 MW in 0.05 MW steps. For each dataset, we select the smallest capacity at which every window group meets two requirements: each task starts no more than 60~min later than in the unconstrained replay in at least 95\% of the 24 h windows, and excess imports do not exceed 0.1\% of the requested energy. We consider two admission policies for workload tasks: (1) \emph{Cap-first} policy, which holds the head-of-queue task until sufficient electricity is available; and (2) \emph{Wait-guard} policy that allows the queue-head task to start once 30~min have elapsed since its arrival if GPUs are available, even when the import limit is exceeded. Each selected capacity is then validated on 13
held-out real extreme windows.

%We size a shared substation using real workload history alone or augmented with 100 windows per extreme type generated by CS, BB, or TDM. With battery limits of $P_{\max}=0.10$~MW and $E_{\max}=0.20$~MWh, we select the smallest import capacity in 0.05~MW steps. Each planning group must keep every task's additional start delay within 60~min in at least 95\% of 24-hour windows, while limiting excess imports to 0.1\% of requested energy. Under wait-guard, the queue-head task may start after 30~min if GPUs are available, even when the import limit is exceeded. 

\subsubsection{Results Under Two Admission Policies}

\begin{figure}[!htbp]
\centering
\includegraphics[width=0.9\columnwidth]{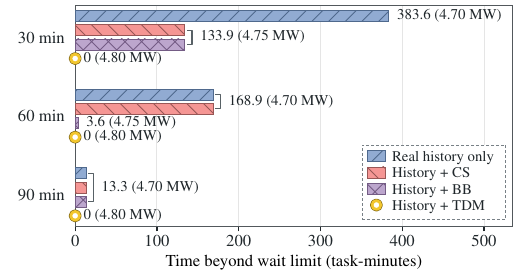}
\caption{Cumulative excess wait across 13 real extreme windows under cap-first admission. Parentheses give selected capacities, brackets group identical results, and circles mark zero.}
\label{fig:flex-delay-sensitivity}
\end{figure}

We compare the four planning datasets under cap-first admission, which delays task starts until sufficient power is available. We select capacity for each dataset at waiting limits of 30, 60, and 90~min. As shown in Fig.~\ref{fig:flex-delay-sensitivity}, TDM selects 4.80~MW throughout, 0.10~MW more than history alone, and keeps every evaluated task within its limit across the 13 held-out real extreme windows. At 30~min, the CS and BB plans both select 4.75~MW and incur 133.9 task-minutes of excess wait. As the limit tightens, the same additional capacity selected by TDM avoids 13.3 task-minutes relative to history alone at 90~min, 168.9 at 60~min, and 383.6 at 30~min.

%At the 30~min limit, CS and BB reduce excess wait relative to history-only planning, but the CS- and BB-based plans select insufficient capacity to satisfy the waiting requirement on held-out extremes. TDM increases the selected capacity by 0.10~MW at every limit. As the waiting limit tightens, more queueing time under history-only planning exceeds the service commitment. Consequently, the added capacity avoids 168.9 task-minutes of excess wait at the 60~min limit and 383.6 at the 30~min limit, as shown in Fig.~\ref{fig:flex-delay-sensitivity}. This indicates greater service benefits from TDM-based capacity planning under tighter start-time requirements.

We then consider the case under the wait-guard policy. Table~\ref{tab:tdm-grid-capacity} shows that all four plans satisfy the waiting requirement on the held-out real extreme windows, but only the TDM-based plan also meets the import requirement. %During planning, TDM-generated arrival extremes produce an excess-import fraction of 0.1127\% at 4.65~MW, exceeding the 0.1\% limit. TDM therefore selects 4.70~MW, which is also the minimum capacity satisfying both requirements on the held-out real extremes. 
We repeat the selection 25 times, each time omitting the generated windows of one initial background, so that 96 windows per extreme type remain. TDM recovers 4.70~MW in 23 of 25 runs, compared with 16 for BB and none for CS. This shows that TDM more consistently identifies capacity requirements that may be missed when relying on waiting performance alone.

\begin{table}[!htbp]
\centering
\caption{Capacity selection and validation on 13 real extreme windows under wait-guard admission.}
\label{tab:tdm-grid-capacity}
\footnotesize
\setlength{\tabcolsep}{1.5pt}
\renewcommand{\arraystretch}{1.13}
\begin{tabular*}{\columnwidth}{@{\extracolsep{\fill}}lccccc@{}}
\toprule
Planning data & \shortstack[c]{Capacity\\(MW)} & \shortstack[c]{Wait\\met} & \shortstack[c]{Excess\\imports (\%)} & \shortstack[c]{Both\\met} & \shortstack{4.70~MW\\after omission} \\
\midrule
History      & 4.60 & 13/13 & 0.30 & No & --- \\
History + CS & 4.60 & 13/13 & 0.30 & No & 0/25 \\
History + BB & 4.65 & 13/13 & 0.13 & No & 16/25 \\
History + \textbf{TDM} & \textbf{4.70} & 13/13 & \textbf{0.04} & \textbf{Yes} & \textbf{23/25} \\
\bottomrule
\end{tabular*}
\end{table}

%\subsubsection{Case Study of a Resource-Extreme Window}
% With the same battery (\(P_{\max}=0.10\)~MW and \(E_{\max}=0.20\)~MWh), planning with TDM workloads selected 4.70~MW under wait-guard admission (Table~\ref{tab:tdm-grid-capacity}) and 4.80~MW under cap-first admission. Fig.~\ref{fig:tdm-grid-supply} compares the two capacities under cap-first admission on a real resource-extreme window. At 12:55 on 1 May, 431 GPUs were idle and the task at the head of the queue needed 32. Starting it at 4.70~MW would have exceeded the available grid and PV power by 98.4~kW. The task had to wait, and later arrivals queued behind it. At 4.80~MW, the same task had 1.6~kW to spare and started on time. The peak number of tasks waiting past their unconstrained start times fell from nine to three, and the longest additional wait fell from 98.55 to 18.55~min, within the 60~min limit.

% \begin{figure}[!htbp]
% \centering
% \includegraphics[width=0.9\columnwidth]{case-mechanism.pdf}
% \caption{Cap-first replay on 1 May. The bars in the shaded region show the power margin for starting the head-of-queue task at 12:55. The curves count tasks still waiting past their unconstrained start times.}
% \label{fig:tdm-grid-supply}
% \end{figure}

\subsubsection{Value of Task-Level Resolution}
\label{sec:flex-task-granularity}
\begin{figure}[!htbp]
\centering
\includegraphics[width=0.9\columnwidth]{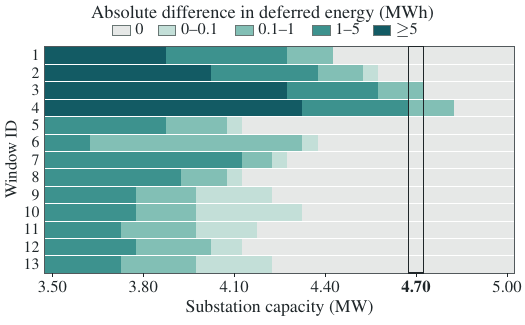}
\caption{Additional energy deferred by splitting tasks into segments of at most 15~min, relative to whole tasks, under cap-first admission. Each row is a real extreme window. The outlined column marks 4.70~MW.}
\label{fig:flex-granularity-sweep}
\end{figure}

These results rely on information that an aggregate power profile cannot provide. Fig. \ref{fig:flex-granularity-sweep} reports the additional energy that becomes deferrable under cap-first admission when tasks are split into segments of at most 15 min. At lower capacities, gains of at least 5~MWh occur in several windows. The gains generally decline as capacity increases, remaining positive at 4.70~MW only in windows~3 and~4. Both workload representations have identical unconstrained power profiles, but shorter jobs provide more opportunities to defer starts, whereas long tasks must run to completion once started. These differences show why task-level data are needed to assess flexibility beyond the aggregate load curve.

%As shown in Fig.~\ref{fig:flex-policy-sweep}, both admission policies recorded zero excess imports across the 13 held-out real extreme windows at 4.75~MW. Their impact on task starts differed. Under cap-first admission, a task blocked by the power limit held up the queue in the resource-extreme window, and the longest additional wait reached 63.55~min. Under wait-guard, the longest additional wait was 30~min, within the 60~min service limit. This difference is invisible in the excess-import metric. By generating individual task arrivals, GPU requirements, and execution durations, TDM lets planners replay the same workload under either policy and measure both grid imports and each task's delay relative to its unconstrained start. Using these two criteria, TDM-based planning selected 4.70~MW under wait-guard, as reported in Table~\ref{tab:tdm-grid-capacity}, and 4.80~MW under cap-first. These selections matched the lowest tested capacities satisfying both requirements on the real extreme windows.

\subsubsection{Admission Policy and Service Delay}
\label{sec:flex-admission-policy}
\begin{figure}[!htbp]
\centering
\includegraphics[width=0.9\columnwidth]{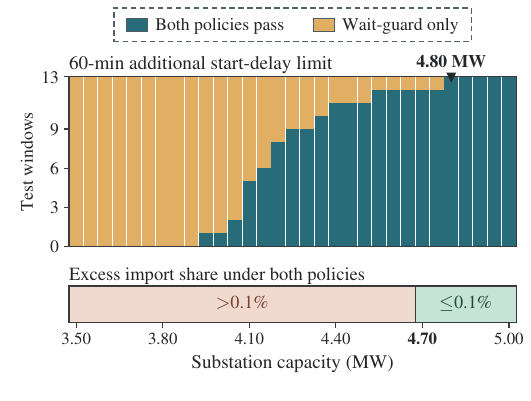}
\caption{Waiting and import compliance on 13 real extreme windows. The bars group windows by which policies meet the 60~min delay limit. The strip shows where both policies meet the 0.1\% excess-import limit.}
\label{fig:flex-policy-sweep}
\end{figure}

We replay the original tasks from all 13 real extreme windows under both admission policies across the same capacity range. The results are shown in Fig.~\ref{fig:flex-policy-sweep}. Wait-guard allows the queue head to start once 30~min have elapsed since its arrival if enough GPUs are free, even when available power is tight. 
With this policy, all 13 windows meet the waiting limit at 4.60~MW. However, excess imports fall within the 0.1\% allowance only at 4.70~MW, which is the capacity selected with TDM-generated workloads in Table~\ref{tab:tdm-grid-capacity}.
%Wait-guard allows the queue head to start once 30~min have elapsed since its arrival if enough GPUs are free, even when available power is tight. 
%All 13 windows meet the waiting limit at 4.65~MW, but bringing excess imports within the 0.1\% allowance required 4.70~MW, the capacity selected using TDM workloads in Table~\ref{tab:tdm-grid-capacity}. 
%Under cap-first admission, a temporary power shortfall at the head of the queue also delays the tasks behind it. At 4.75~MW, excess imports were zero, but only 12 of 13 windows met the 60~min waiting limit. The minimum capacity that met both requirements under cap-first admission was 4.80~MW. These results show that the capacity needed to satisfy both requirements depends on how admission control balances queueing delays and excess imports, even for the same workload.
Under cap-first admission, a power shortfall that holds the queue-head task also delays every task behind it. At 4.75~MW, excess imports are zero, but only 12 of the 13 windows meet the 60~min waiting limit, so both requirements are first met at 4.80~MW. Thus, even for the same workload, the required capacity depends on how the admission policy balances queueing delays and excess imports.

\section{Conclusion}
\label{sec:conclusion}
This paper develops a TDM for controllable generation of task-resolved GPU workloads under arrival, resource, and mixed extremes. Experiments on AcmeTrace show the following:
\begin{enumerate}
    \item TDM improves ordinary-workload fidelity, reducing the distributional discrepancy by 31.3\% relative to CS.
    \item TDM generates more diverse extremes, with subtype coverage of 60.0\%, 52.8\%, and 30.0\% for arrival, resource, and mixed extremes, versus at most 30.4\% for the baselines.
    \item TDM attains 92.4\%, 99.2\%, and 100\% of arrival-, resource-, and mixed-extreme requests, respectively.
    \item Under wait-guard admission, only the substation sizing plan with TDM-generated extremes satisfies both the task waiting-time and grid import limits on the held-out real extreme windows in this comparison.
   % \item Task-level generated data are needed to assess the flexibility of data centers more accurately.
\end{enumerate}
In the future, we will extend TDM to more diverse workload types and patterns to better support the study of grid-interactive data centers.

\bibliographystyle{IEEEtran}
\bibliography{ref}

\clearpage
\appendices
\numberwithin{equation}{section}
\renewcommand{\theequation}{\Alph{section}\arabic{equation}}
\raggedbottom

\section{Extreme-Scenario Subtypes and Diversity Metrics}
\label{app:extreme-diversity}

%This appendix specifies the subtype definitions and diversity metrics. The same evaluation rules are applied to TDM, CS, and BB. Each scenario is a 24~h set of newly submitted tasks $\mathcal W_T$; tasks already running or queued in the initial background are excluded from these statistics. A task's full duration is used even when its execution extends beyond the window.

This appendix defines the extreme-scenario subtypes and the diversity metrics used in Sections \ref{sec:diversity} and \ref{sec:IV-E}. The same rules apply to TDM, CS, and BB. All statistics are computed over the tasks newly submitted within a 24 h window $\mathcal W_T$, excluding tasks already running or queued in the initial background. Full task durations are used even when execution extends beyond the window.

\subsection{Extreme Severity and Subtype Assignment}

For a generated workload $\mathcal W_T$, the normalized arrival and resource intensities $s_A$ and $s_R$ follow Eq.~\eqref{eq:extreme_intensities}. To measure the severity of a request of type $c\in\{\mathrm A,\mathrm R,\mathrm M\}$, we use
\begin{equation}
I_c(\mathcal W_T)=
\begin{cases}
s_A(\mathcal W_T), & c=\mathrm A,\\
s_R(\mathcal W_T), & c=\mathrm R,\\
\min\{s_A(\mathcal W_T),s_R(\mathcal W_T)\}, & c=\mathrm M.
\end{cases}
\label{eq:app-diversity-intensity}
\end{equation}
The mixed severity is the smaller of the two normalized intensities because an M request requires both to reach their thresholds. The five severity bands are $[1,2)$, $[2,4)$, $[4,8)$, $[8,16)$, and $[16,\infty)$. A workload is assigned a severity band only if it attains the requested condition $\mathcal W_T\in\Omega_c$ in Eq.~\eqref{eq:extreme_regions}. Consequently, a failed request does not receive an extreme-subtype label. Since the target regions overlap, an A or R request that also satisfies the mixed condition is still counted in its own family.

\subsection{Temporal Morphology}

Let $\Delta=1$~h, $H=24$, and $h=0,\ldots,H-1$. We assign each newly submitted task to the hour containing its arrival time $a_i$ and calculate the hourly task counts and submitted full GPU time as
\begin{equation}
\begin{aligned}
N_h &= \sum_{i=1}^{N_T}\mathbf{1}\{h\Delta\leq a_i<(h+1)\Delta\},\\
L_h &= \sum_{i=1}^{N_T}G_iD_i\,\mathbf{1}\{h\Delta\leq a_i<(h+1)\Delta\}.
\end{aligned}
\label{eq:app-diversity-hourly}
\end{equation}
Here $\mathbf{1}\{\cdot\}$ is the indicator function, which equals 1 if the arrival time of task $i$ falls within hour $h$, i.e., $a_i \in [h\Delta, (h+1)\Delta)$, and 0 otherwise. Note that $L_h$ assigns the entire GPU-time demand $G_iD_i$ of a task to its arrival hour, rather than the GPU time executed in that hour. The normalized hourly profiles are
\begin{equation}
\widehat\pi_h^A=\frac{N_h}{\sum_{j=0}^{H-1}N_j},\qquad
\widehat\pi_h^R=\frac{L_h}{\sum_{j=0}^{H-1}L_j}.
\label{eq:app-diversity-profiles}
\end{equation}
%The denominators are positive for attained A and R requests, respectively, and both are positive for attained M requests. 
For A and R, the temporal concentration measures are
\begin{equation}
\mathrm{HHI}_A=\sum_{h=0}^{H-1}(\widehat\pi_h^A)^2,\qquad
\mathrm{HHI}_R=\sum_{h=0}^{H-1}(\widehat\pi_h^R)^2.
\label{eq:app-diversity-hhi}
\end{equation}
A larger value indicates demand concentrated in fewer hours. For M, the arrival–resource alignment is measured by
%Larger values correspond to demand concentrated into fewer hours, while smaller values indicate a more dispersed profile. For M, the arrival--resource alignment is
\begin{equation}
\mathrm{OV}_M=\sum_{h=0}^{H-1}
\min\{\widehat\pi_h^A,\widehat\pi_h^R\},
\label{eq:app-diversity-overlap}
\end{equation}
which lies in $[0, 1]$. A larger value means that task arrivals and submitted GPU-time demand are more closely aligned across hours. 
Each morphology statistic is split into two classes by its training-data median, fixed before evaluation and shared across all methods. The two classes are dispersed/concentrated for A and R, and lower/higher alignment for M. Crossing the five severity bands with these two classes defines ten subtypes for each request family.

\subsection{Extreme Subtype Coverage}
For each method and request family $c$, we generate $n = 10$ workloads from each of $B = 50$ initial backgrounds. Let $\mathcal S_{b,c}$  denote the set of distinct subtypes attained from background $b$. The extreme-subtype coverage is
%For each method and request family $c$, the evaluation uses $B=50$ initial backgrounds with $n=10$ attempts per background. Let $\mathcal S_{b,c}$ be the set of distinct subtype labels attained by the ten generated workloads for background $b$. Non-attaining attempts add no subtype and are not replaced. The per-background extreme-subtype coverage is $|\mathcal S_{b,c}|/10$, and the reported percentage is
\begin{equation}
\mathrm{ESC}_{10}(10)=\frac{100}{B}
\sum_{b=1}^{B}\frac{|\mathcal S_{b,c}|}{10},
\label{eq:app-diversity-esc}
\end{equation}
i.e., the average share of the ten subtypes reached within ten attempts from a single background. The pooled subtype count in Table~\ref{tab:tdm-extreme-diversity} is
%Thus, $\mathrm{ESC}_{10}(10)$ measures the average fraction of the ten possible subtypes covered within ten attempts from a single background. The pooled subtype count in Table~\ref{tab:tdm-extreme-diversity} is
\begin{equation}
N_{\mathrm{pooled},c}=\left|\bigcup_{b=1}^{B}\mathcal S_{b,c}\right|,
\label{eq:app-diversity-pooled}
\end{equation}
i.e., the number of distinct subtypes reached across all backgrounds, with a maximum of ten. $\mathrm{ESC}_{10}(10)$ reflects how reliably diverse subtypes are reached from an individual background, whereas $N_{\mathrm{pooled},c}$ only indicates which subtypes are reachable overall.

%It counts the distinct subtypes reached when the outputs from all backgrounds are combined, with a maximum of ten. Unlike the per-background metric, pooled coverage does not measure how reliably each subtype can be reached from an individual background. Both metrics use the same attempted generations, fixed subtype definitions, and identical evaluation budgets for TDM, CS, and BB. In Fig.~\ref{fig:tdm-comparison}, the marker for each subtype summarizes the fraction of backgrounds whose set $\mathcal S_{b,c}$ contains that subtype.

\section{Model and Metrics for Section \ref{sec:tdm-grid-capacity}}
\label{app:grid-capacity-model}

This appendix introduces the model and metrics used for evaluating how the generated workload scenarios influence the grid analysis results in Section \ref{sec:tdm-grid-capacity}. Consider a data center connected to a shared substation under a time-varying import agreement. When the available import headroom decreases, queued task starts may be deferred. We study how much substation capacity is needed to meet the specified waiting and excess-import requirements.

%This appendix describes flexible interconnection at a shared substation. A data center can connect without prior grid expansion if it accepts a time-varying import limit. When the limit tightens, the data center can defer task starts. We quantify the resulting delays and determine the minimum substation capacity that satisfies the waiting and import requirements. We compare plans based on real history alone and on history augmented with generated extremes, then validate the selected capacities on held-out real extreme windows. Sections~\ref{app:flex-replay}--\ref{app:flex-control} define the workload, grid, storage, and admission models. Sections~\ref{app:flex-metrics}--\ref{app:flex-protocol} define the metrics, capacity criterion, and experimental procedure. Tables~\ref{tab:flex-symbols} and~\ref{tab:flex-parameters} summarize the notation and parameter values.

\subsection{Model}

\subsubsection{Workload Replay and Power Demand}
\label{app:flex-replay}

A workload window covers $T=86{,}400$~s (24~h) and is divided into $K=288$ intervals of length $\tau=300$~s, i.e., $\Delta t=1/12$~h. The task set $\mathcal{J}$ contains the tasks submitted within the window and the jobs already running or queued at its start. Task $i$ is described by its arrival time $a_i$, GPU count $G_i$, duration $D_i$, and the average total power $P_i$ drawn by all of its GPUs while running. Tasks are replayed on a cluster of $G^{\max}$ GPUs under first-come, first-served scheduling: only the head-of-queue task may start, it starts as soon as it passes the admission rule introduced later in Section \ref{app:flex-control}, and a running task is never interrupted. Let $s_i$ denote the start time of
task $i$ and $y_i(t)=\mathbf{1}\{s_i\le t<s_i+D_i\}$ its running indicator, where $\mathbf{1}\{\cdot\}$ equals one when its condition holds and zero otherwise. Tasks already running at the window start have $s_i<0$. We use aggregate GPU power as a proxy for IT power:
\begin{equation}
\begin{split}
p^{\mathrm{IT}}(t)
=
\sum_{i\in\mathcal J}P_i y_i(t)
+
P^{\mathrm{idle}}
\bigg(
G^{\max}-\sum_{i\in\mathcal J}G_i y_i(t)
\bigg).
\end{split}
\label{eq:app-it-power}
\end{equation}
Here $P^{\mathrm{idle}}$ is the idle power per GPU. The interval-average proxy and estimated facility power are
\begin{align}
\bar p_k^{\mathrm{IT}}
&=
\frac{1}{\tau}
\int_{k\tau}^{(k+1)\tau}p^{\mathrm{IT}}(t)\,dt,
\quad k=0,\ldots,K-1,
\label{eq:app-it-average}\\
p_k^{\mathrm{dc}}
&=
\gamma_{\mathrm{fac}}\bar p_k^{\mathrm{IT}}.
\label{eq:app-facility-power}
\end{align}
Here $\gamma_{\mathrm{fac}}=1.875$ accounts for non-GPU IT power and facility overhead. It is obtained from the reported
PUE of 1.25 and GPU share of approximately two thirds of GPU-server power~\cite{hu2024characterization}, with GPU-server power used to approximate total IT power. Admission checks use the instantaneous facility-power estimate $p^{\mathrm{dc}}(t)=\gamma_{\mathrm{fac}}p^{\mathrm{IT}}(t)$.

\subsubsection{On-Site Storage}
\label{app:flex-storage}

Battery energy $E_k$ evolves as
\begin{equation}
\begin{aligned}
 E_{k+1}&=E_k+\Delta t\!\left(\eta^{\mathrm{ch}}p_k^{\mathrm{ch}}
                         -p_k^{\mathrm{dis}}/\eta^{\mathrm{dis}}\right),\\
\hspace{1em}E^{\min}&\le E_k\le E^{\max},
\end{aligned}
\label{eq:app-battery-state}
\end{equation}
where $\eta^{\mathrm{ch}}$ and $\eta^{\mathrm{dis}}$ are the charging and discharging efficiencies and $E_0$ is the initial energy. Given the rated power $\bar p^{\mathrm{bat}}$, the discharging and charging powers available in interval $k$ are
\begin{equation}
\begin{aligned}
 \bar p_k^{\mathrm{dis}}&=\min\!\left\{\bar p^{\mathrm{bat}},\frac{\eta^{\mathrm{dis}}(E_k-E^{\min})}{\Delta t}\right\},\\
 \bar p_k^{\mathrm{ch}}&=\min\!\left\{\bar p^{\mathrm{bat}},\frac{E^{\max}-E_k}{\eta^{\mathrm{ch}}\Delta t}\right\}.
\end{aligned}
\label{eq:app-battery-power-limits}
\end{equation}
% All 24-h replay windows use the same background-load and PV profiles, reset at each window start independently of the workload's calendar time. Let $h_k=(k+1/2)\Delta t$ denote the midpoint of interval $k$ in hours from the window start. The profiles, in MW, are
% \[
% \begin{aligned}
% B_k
% &= B^{\mathrm{base}}
% \left[0.8+0.15\cos\!\left(\frac{2\pi(h_k-18)}{24}\right)\right],\\
% p_k^{\mathrm{pv}}
% &= \bar p^{\mathrm{pv}}
% \max\!\left\{0,\sin\!\left(\frac{\pi(h_k-6)}{12}\right)\right\}.
% \end{aligned}
%\]
With $\bar P_k$ denoting the grid import limit, the battery follows a simple dispatch rule. Let
\begin{equation}
 \delta_k=p_k^{\mathrm{dc}}-p_k^{\mathrm{pv}}-\bar P_k
\label{eq:app-power-deficit}
\end{equation}
denote the amount by which the net facility demand exceeds the limit, and let $[x]^+=\max\{x,0\}$. The battery discharges to cover a positive excess and otherwise charges using the headroom below the limit:
\begin{equation}
\begin{aligned}
 p_k^{\mathrm{dis}}&=\min\{\bar p_k^{\mathrm{dis}},[\delta_k]^+\},\\
 p_k^{\mathrm{ch}}&=\min\{\bar p_k^{\mathrm{ch}},[-\delta_k]^+\}.
\end{aligned}
\label{eq:app-battery-dispatch}
\end{equation}

\subsubsection{Import Limit}
\label{app:flex-import}

The data center is supplied by a substation of capacity $C$ that also serves other electrical load $B_k$. The data center has an on-site PV generator and battery energy storage. The data center's import limit is the capacity remaining after the substation serves the other electrical load,
\begin{equation}
 \bar P_k=\max\{0,C-B_k\}.
\label{eq:app-import-limit}
\end{equation}

With available PV power $p_k^{\mathrm{pv}}$ and battery charging and discharging powers $p_k^{\mathrm{ch}}$ and $p_k^{\mathrm{dis}}$, the electricity imports from the power grid satisfies
\begin{align}
    p_k^{\mathrm{grid}} = p_k^{\mathrm{dc}}-p_k^{\mathrm{pv}}-p_k^{\mathrm{dis}}+p_k^{\mathrm{ch}}\le \bar P_k.
\end{align}
PV output in excess of the facility demand and the charging demand is curtailed, so the import is never negative.

The parameters of the model are provided in Table~\ref{tab:flex-parameters}.

\begingroup
\edef\flexPreviousTableCount{\number\value{table}}
\setcounter{table}{0}
\renewcommand{\thetable}{B-\Roman{table}}
\providecommand{\theHtable}{}
\renewcommand{\theHtable}{flex.B.\arabic{table}}
\begin{table}[!htbp]
\caption{Parameters for substation capacity planning.}
\label{tab:flex-parameters}
\centering
\footnotesize
\setlength{\tabcolsep}{2pt}
\renewcommand{\arraystretch}{1.0}
\begin{tabular}{@{}>{\raggedright\arraybackslash}p{.25\linewidth}@{\hspace{.02\linewidth}}>{\raggedright\arraybackslash}p{.39\linewidth}@{\hspace{.02\linewidth}}>{\raggedright\arraybackslash}p{.32\linewidth}@{}}
\toprule
Symbol & Meaning & Value\\
\midrule
\(G^{\max}, P^{\mathrm{idle}}\) & Cluster size, idle power per GPU & 2,288 GPUs, 60 W/GPU\\
\(T,K,\tau\) & Window length, interval count, interval length & 24 h, 288, 300 s\\
\(\Delta t\) & Interval length in hours & \(1/12\) h\\
\(\gamma_{\mathrm{fac}}\) & GPU-to-facility power multiplier & 1.875\\
\(B^{\mathrm{base}},\bar p^{\mathrm{pv}}\) & Nominal demand of other customers, peak PV power & 3.715 MW, 0.30 MW\\
\(\bar p^{\mathrm{bat}}\) & Maximum charge and discharge power & 0.10 MW each\\
\(E^{\min},E^{\max},E_0\) & Minimum, maximum, and initial stored energy & 0.02, 0.20, 0.10 MWh\\
\(\eta^{\mathrm{ch}},\eta^{\mathrm{dis}}\) & Charge and discharge efficiencies & 0.95 each\\
\(W^{\mathrm g}\) & Wait-guard threshold from arrival & 30 min\\
\(\bar W\) & Additional start-delay limit & 60 min (main), 30, 60, 90 min (sensitivity)\\
\(\alpha\) & Maximum fraction of windows exceeding the waiting limit & 0.05 (5\%)\\
\(\varepsilon\) & Maximum excess imports as a fraction of requested energy & 0.001 (0.1\%)\\
\(\mathcal C\) & Candidate substation capacities & 3.50--5.00 MW in 0.05 MW steps\\
\(N^{\mathrm{gen}}\) & Generated windows per method and extreme type & 100 (4 per state across 25 states)\\
\(L^{\mathrm p}\) & Maximum segment length & 15 min\\
\bottomrule
\end{tabular}
\end{table}

\setcounter{table}{\flexPreviousTableCount}
\endgroup

\subsection{Admission Control}
\label{app:flex-control}

The data center manages its grid imports by controlling when queued tasks start. Starting task $i$ switches its GPUs from idle to active and increases the facility power by
%The data center manages its imports by choosing when queued tasks start. The admission decision tests whether starting the head task would exceed the power available. When task $i$ starts, its GPUs switch from idle to active, raising facility power by
\begin{equation}
 \Delta p_i
=
\gamma_{\mathrm{fac}}
\left(P_i-P^{\mathrm{idle}}G_i\right).
\label{eq:app-task-power-increment}
\end{equation}
In interval~$k$, the scheduler evaluates the following GPU and power conditions using the cluster state immediately before each admission decision.
\begin{subequations}\label{eq:app-admission-conditions}
\begin{align}
 & G_i\le G^{\max}-\sum_{j\in\mathcal J}G_j y_j(t), \label{eq:app-admission-gpu}\\
 & p^{\mathrm{dc}}(t)+\Delta p_i\le\bar P_k+p_k^{\mathrm{pv}}. \label{eq:app-admission-power}
\end{align}
\end{subequations}
Both policies require enough idle GPUs to start the head-of-queue job~$i$, as specified by~\eqref{eq:app-admission-gpu}. The \emph{cap-first} policy also requires the projected facility demand immediately after startup to be no greater than the grid import limit plus the available PV output, as specified by~\eqref{eq:app-admission-power}. The \emph{wait-guard} policy applies the same power check but waives it for job~$i$ once $t-a_i \geq W^{\mathrm g}$, where $a_i$ is its arrival time.

\subsection{Metrics}

This section defines the metrics reported in Section \ref{sec:tdm-grid-capacity}. Each window $w$ is replayed twice with the same tasks, initial cluster state, GPU capacity, and first-come, first-served order: once without the import limit (the unconstrained replay, marked by the superscript 0) and once with the limit at substation capacity $C$ under an admission policy $\pi$.

\subsubsection{Additional Start Delay and Waiting Compliance} 
Let \(s_{iw}^{(0)}\) and \(s_{iw}\) be the start times of task $i$ in the unconstrained and limited replays, respectively, measured in seconds from the window origin. We evaluate tasks that start within the unconstrained window, \(\mathcal J_w^0=\{i:0\leq s_{iw}^{(0)}<T\}\). The additional start delay of a task and the maximum additional delay in its window are
\begin{equation}
\omega_{iw}=\frac{s_{iw}-s_{iw}^{(0)}}{60},
\qquad W_w^{\max}=\max_{i\in\mathcal J_w^0}\omega_{iw},
\label{eq:app-additional-wait}
\end{equation}
with \(W_w^{\max}=0\) if \(\mathcal J_w^0\) is empty. For a task still waiting at the end of the window, $s_{iw}$ is replaced by $T$, which gives a lower bound on its delay. A window meets the waiting requirement if $W_w^{\max} \le \bar W$, and the waiting compliance of a group of windows is the fraction of such windows:
\begin{align}
    F_{\mathcal{G}}=\frac{1}{|\mathcal{G}|}\sum_{w \in \mathcal{G}}\mathbf{1}\{W_w^{\max} \le \bar W\}.
\end{align}

\subsubsection{Excess Grid Imports} 
In interval \(k\) of window \(w\), let \(p_{wk}^{\mathrm{grid}}\) denote mean grid import after accounting for on-site PV and battery dispatch, \(\bar P_k(C)\) the permitted grid import, and \(p_{wk}^{\mathrm{dc},0}\) the mean facility demand in the unconstrained replay. The energy imported above the limit, the requested energy, and the excess-import ratio of group $\mathcal{G}$ are
\begin{equation}
\begin{aligned}
E_w^{\mathrm{exc}}&=\Delta t\sum_{k=0}^{K-1}[p_{wk}^{\mathrm{grid}}-\bar P_k(C)]^+,\\
E_w^{\mathrm{req}}&=\Delta t\sum_{k=0}^{K-1}p_{wk}^{\mathrm{dc},0},\\
\rho_{\mathcal G}&=\frac{\sum_{w\in\mathcal G}E_w^{\mathrm{exc}}}{\sum_{w\in\mathcal G}E_w^{\mathrm{req}}}.
\end{aligned}
\label{eq:app-energy-metrics}
\end{equation}
We report \(100\rho_{\mathcal G}\) as a percentage. A group meets both requirements (``Both met'' in Table \ref{tab:tdm-grid-capacity}) if $F_{\mathcal{G}}\ge 1-\alpha$ and $\rho_{\mathcal{G}}\le \varepsilon$.

\subsubsection{Cumulative Excess Wait}
Fig.~\ref{fig:flex-delay-sensitivity} reports cumulative excess wait over $\mathcal R$, the set of 13 held-out real extreme windows, in task-minutes:
\begin{equation}
L_{\mathcal R}(C,\pi;\bar W)
  =\sum_{w\in\mathcal R}\sum_{i\in\mathcal J_w^0}
     [\omega_{iw}(C,\pi)-\bar W]^+.
\label{eq:flex-cum-excess-wait}
\end{equation}
Each
planning dataset is evaluated at the capacity it selects for that waiting limit.

\subsubsection{Additional Deferred Energy} 
We replay each real extreme window under cap-first admission with two representations of the same workload. In the first, each whole task is released at its unconstrained start time. In the second, we divide the task into independently schedulable segments of at most 15~min. Each segment retains the task's GPU count and running power and is released when that segment would begin in the unconstrained run. Both representations therefore reproduce the same unconstrained facility demand. Let \(p_{wk,r}^{\mathrm{dc}}\) denote mean facility demand under the import limit with representation \(r\). The energy deferred in the window and the change due to segmentation are
\begin{equation}
\begin{aligned}
E_{w,r}^{\mathrm{def}}&=\Delta t\sum_{k=0}^{K-1}[p_{wk}^{\mathrm{dc},0}-p_{wk,r}^{\mathrm{dc}}]^+,\\
\Delta E_w^{\mathrm{def}}&=E_{w,\mathrm{seg}}^{\mathrm{def}}-E_{w,\mathrm{whole}}^{\mathrm{def}}.
\end{aligned}
\label{eq:app-deferred-energy}
\end{equation}
A positive $\Delta E_w^{\mathrm{def}}$ means that segmentation shifts more energy out of its original
intervals.

\subsection{Capacity Selection}
\label{app:flex-selection}

%We size the shared substation using four planning datasets. All four include the same 420 ordinary and 51 extreme historical windows, assessed as two separate groups. Each augmented dataset also includes 100 arrival-extreme, 100 resource-extreme, and 100 mixed-extreme windows from one generator (CS, BB, or TDM). We assess each generated extreme type separately so that a violation in one group can affect the capacity decision.

Let $\mathcal D$ denote the collection of window groups used by a planning dataset, with $\mathcal G\in\mathcal D$ a set of 24~h workload windows. All four planning datasets share two historical groups (420 ordinary windows and 51 extreme windows), and each augmented dataset adds three generated groups of 100 windows each, one per extreme type (A, R, and M). For an admission policy $\pi$ and a waiting limit $\bar W$, we replay every group $\mathcal{G}$ of a dataset at each candidate capacity $C \in \mathcal{C}$. Let $F_{\mathcal G}$ be the fraction of windows in \(\mathcal G\) that meet the waiting limit and $\rho_{\mathcal G}$ the excess-import ratio of $\mathcal{G}$. The dataset selects the smallest capacity that is feasible for all of its groups:
\begin{equation}
\begin{gathered}
\mathcal C_{\mathcal G}=\{C\in\mathcal C:F_{\mathcal G}\geq 1-\alpha,\ \rho_{\mathcal G}\leq\varepsilon\},\\
C^*(\mathcal D,\pi;\bar W)=\min\Bigl(\bigcap_{\mathcal G\in\mathcal D}\mathcal C_{\mathcal G}\Bigr).
\end{gathered}
\label{eq:app-capacity-selection}
\end{equation}
We use $1-\alpha=0.95$ and $\varepsilon=0.001$. Under wait-guard admission, we select capacity for a 60~min waiting limit. Under cap-first admission, we repeat capacity selection separately for \(\bar W\in\{30,60,90\}\)~min, keeping the battery limits and the excess-import allowance fixed. Each selected capacity is then evaluated on a set of 13 held-out real extreme windows. 
% For the omission analysis in Table~\ref{tab:tdm-grid-capacity}, let $C^*_{m,-b}$ denote the capacity selected for method $m$ after removing the generated windows associated with initial background $b$ while retaining the real history. The reported count is
% \begin{equation}
% H_m=\sum_{b=1}^{25}
% \mathbf{1}\{C^*_{m,-b}=4.70\,\mathrm{MW}\}.
% \end{equation}

\begin{figure*}[!t]
  \centering
  \includegraphics[width=\textwidth]{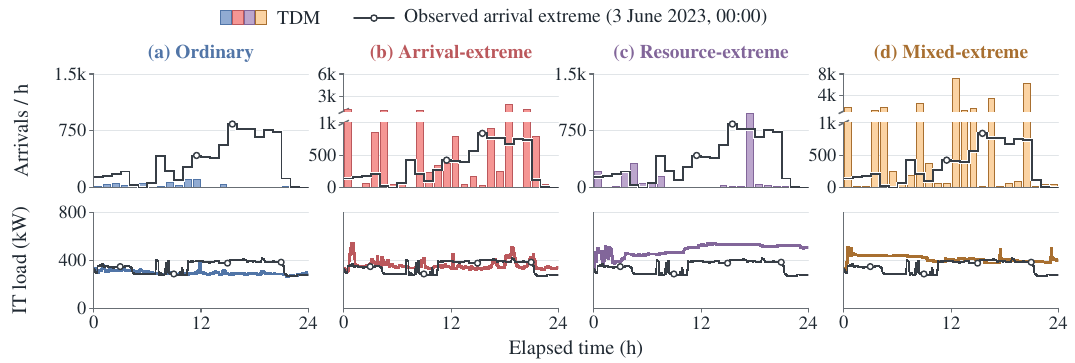}
  \caption{Hourly arrivals and modeled IT load for the arrival-extreme window beginning at midnight on 3 June 2023. Colors identify the TDM controls. The black trace in each panel shows the same recorded continuation.}
  \label{fig:app-observed-arrival}
\end{figure*}

\begin{figure*}[!t]
  \centering
  \includegraphics[width=\textwidth]{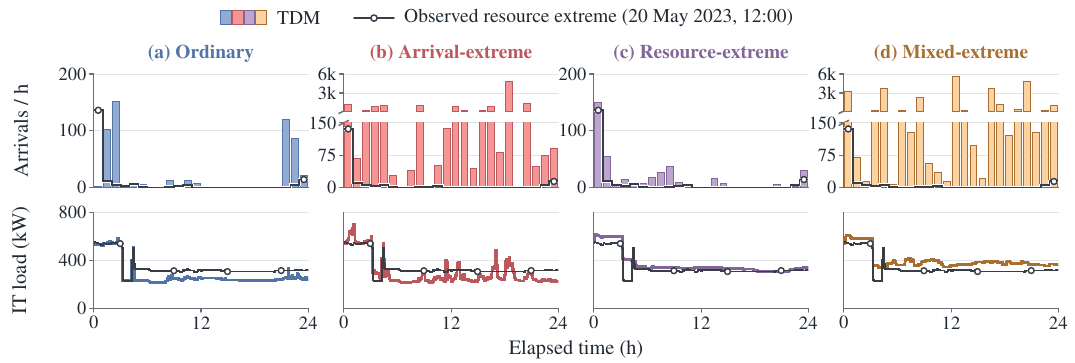}
  \caption{Hourly arrivals and modeled IT load for the resource-extreme window beginning at noon on 20 May 2023. Panel~(c) shows a TDM realization selected for similarity to the recorded arrival peak and load trajectory.}
  \label{fig:app-observed-resource}
\end{figure*}

\section{Supplementary experimental results}
\label{app:observed-extreme-workloads}

Fig. \ref{fig:tdm-scenarios} in Section \ref{sec:tdm-e1} compares the four generated workloads, using the same actual ordinary workload as the initial background. To further show the performance of TDM when using actual extremes as initial background, we provide supplementary results in Fig. \ref{fig:app-observed-arrival} and Fig. \ref{fig:app-observed-resource}.

Fig.~\ref{fig:app-observed-arrival} shows the four generated workloads from the same arrival-extreme initial background. The generated ordinary scenario in Fig.~\ref{fig:app-observed-arrival}(a) has a low-arrival reference, with IT load remaining near 300~kW for much of the window. The generated arrival extreme scenario in Fig.~\ref{fig:app-observed-arrival}(b) has pronounced submission bursts and captures the daily mean IT load of the observed arrival extreme, yielding 359~kW compared with 346~kW in the recorded workload. The generated resource extreme scenario in Fig.~\ref{fig:app-observed-arrival}(c) presents a different form of stress: IT load remains near 500~kW through much of the second half, even though most hours have few new arrivals. The generated mixed extreme scenario in Fig.~\ref{fig:app-observed-arrival}(d) combines repeated bursts of several thousand tasks per hour with an IT load that stays near 400~kW between bursts. Together, these cases show how TDM can vary submission volume and sustained GPU load from a common initial state.

Fig.~\ref{fig:app-observed-resource} illustrates the four generated workloads from the same resource-extreme initial background. Under ordinary generation in Fig.~\ref{fig:app-observed-resource}(a), submissions cluster near the beginning and end of the window, while IT load settles at a lower level after its initial decline. The generated arrival extreme scenario in Fig.~\ref{fig:app-observed-resource}(b) introduces bursts throughout the window and produces several short-lived load peaks. The generated resource extreme scenario in Fig.~\ref{fig:app-observed-resource}(c), selected for comparison with the recorded workload, captures both the first-hour arrival peak and the subsequent load decline. The first hour contains 150 generated tasks compared with 136 recorded tasks, and the two load curves settle at similar levels, with a mean absolute difference of 30.8~kW across the 5-min intervals. The generated mixed extreme scenario in Fig.~\ref{fig:app-observed-resource}(d) combines repeated arrival bursts with a sustained load of roughly 350-400~kW after the initial decline. Comparing panels~(b) and~(d) shows the distinction particularly clearly: both generate large arrival bursts, while mixed control also sustains a higher load between them.

\vfill

\end{document}